\documentclass[11pt]{article}
\usepackage[a4paper,margin=25mm]{geometry}
\usepackage{amsmath,amssymb,amsthm,mathtools,booktabs,array}
\usepackage[T1]{fontenc}
\usepackage{lmodern,microtype}
\usepackage[colorlinks=true,linkcolor=blue,citecolor=blue,urlcolor=blue]{hyperref}
\hypersetup{pdftitle={BCH codes and the scalar-orbit double resolution of Boolean Steiner quadruple systems}}
\newtheorem{theorem}{Theorem}[section]
\newtheorem{lemma}[theorem]{Lemma}
\newtheorem{proposition}[theorem]{Proposition}
\newtheorem{corollary}[theorem]{Corollary}
\theoremstyle{definition}
\newtheorem{construction}[theorem]{Construction}
\theoremstyle{remark}
\newtheorem{remark}[theorem]{Remark}
\newcommand{\F}{\mathbb F}
\newcommand{\cH}{\mathcal H}
\newcommand{\cK}{\mathcal K}
\newcommand{\cC}{\mathcal C}
\newcommand{\cL}{\mathcal L}
\newcommand{\supp}{\operatorname{supp}}
\newcommand{\wt}{\operatorname{wt}}
\newcommand{\AGL}{\operatorname{AGL}}
\newcommand{\SQS}{\operatorname{SQS}}

\newcommand{\Bfour}{\mathcal B_4}
\title{A coding-theoretic proof of the double resolvability of Boolean Steiner quadruple systems\footnote{Supported by  National Natural Science Foundation of China under Grant 12571346.}}
\author{Junling  Zhou\footnote{School of Mathematics and Statistics, Beijing Jiaotong University,  Beijing  100044, China; Hebei Provincial Key Laboratory of Mathematical Theory and Analysis for Network and Data Science, Beijing Jiaotong University,  Beijing  100044, China.  Email: {\tt jlzhou@bjtu.edu.cn}}}
\date{}

\begin{document}
\maketitle
\begin{abstract}
 In this paper a coding-theoretic proof  is provided for the  $(2,3)(1,1)$-double resolvability of the Boolean Steiner quadruple systems of order $q=2^m$, where $m\ge3$ is odd. As a subcode of the  extended Hamming code of length $q$, an extended BCH code  $\cK$ with parameters $[q,q-3m-1,8]$ is defined by using the cubic and quintic checks. For $m\ge5$, Prescribing a nonzero cubic syndrome determines a single coset of $\cK$, whose weight-four supports form a parallel class.  Then an equation relating the cubic and quintic syndromes  defines $(q-2)/6$ nonlinear binary codes with parameters $(q,2^{q-2m-1},4)$, whose weight-four supports are a union of $q-1$ distinct cosets of $\cK$.  This offers the desired $(2,3)(1,1)$-double resolution of the Boolean Steiner quadruple system, supported by weight-four codewords in the extended Hamming code. %The coding-theoretic construction is proved to coincide with the known geometric construction if we limit considerations only to the weight-four codewords. 
 As a comparison with the known coding-realizable double resolution of the Boolean Steiner
quadruple systems of order $q=2^m$ with $m$ even, translate partitions of the extended Hamming code  are displayed for odd $m$, with focus on different design decompositions.  Notably, research on the minimum-weight supports of $\cK$ yields three new classes of doubly resolvable $3$-designs with block size eight.

%For $m\ge5$, each $(2,3)$-resolution class is
%the set of minimum-weight supports of an explicitly defined nonlinear
%binary code with parameters $(q,2^{q-2m-1},4)$. The defining equation
%relates the cubic and quintic syndromes of the extended Hamming code.
%For $m\ge5$, each parallel class is exactly the set of weight-four
%supports in one coset of the extended triple-error-correcting BCH code $[q,q-3m-1,8]$.
%We present the geometric and coding constructions separately and prove
%that they agree on the same point set at both levels of the resolution.
%We compare this description with Preparata translate partitions in even
%dimension and determine the weight-four supports in a natural translate
%partition for odd dimension. We also determine the binary span and
%translation kernel of the nonlinear codes, characterize the constituents
%that admit a linear realization, and recover the classical $3$-design
%on the minimum-weight supports of the BCH kernel. The case $q=8$ is
%treated explicitly.
\end{abstract}



\section{Introduction}

The interactions between coding theory and design theory have been extensively explored. A great deal of work studies combinatorial designs produced from linear codes and nonlinear codes, see for example~\cite{Key,Cameron,Ding,Tonchev1} and references therein. Employing the  support set of codewords of a fixed weight yields  a large quantity of $t$-designs, which enrich the theory of designs dramatically.  In recent years, infinite families of 3-designs and 4-designs produced from codes received much attention~\cite{BCH-4-design,Cao1,Yan}. This paper develops this line further. We are concerned with the intrinsic properties of the designs supported by binary codes. In particular, the resolvability of the support designs interests us most.

A Steiner quadruple system of order $v$, denoted by $\SQS(v)$, is a
$3$-$(v,4,1)$ design. It is $(2,\mu)(1,1)$-doubly resolvable if its
blocks can be partitioned into $2$-$(v,4,\mu)$ designs and then each of these constituent 
2-designs can be partitioned into parallel classes. Baker~\cite{Baker} and Zinoviev and Zinoviev~\cite{ZZ}  established the
existence of $(2,1)(1,1)$-doubly resolvable $\SQS(v)$s for every $v=2^{m}$ with $m$ even; their proofs are based on a partition of the extended Hamming code into translates of extended Preparata code. 
Xu, Bao and Ji~\cite{XBJ} presented the
existence of $(2,3)(1,1)$-doubly resolvable  $\SQS(v)$s for every $v=2^{m}$ with $m$ odd; their proofs utilized a series of combinatorial recursive constructions. In their
concluding discussion they asked if there is a construction for odd binary dimension analogous to
the known construction for even dimension. 
%The latter belongs to a classical connection between partitions of Hamming codes,
%Preparata codes, and resolutions of Boolean quadruple systems; see also~\cite{BLW,ZZ}.

Let  $m$ be odd. The affine group $\AGL(1,2^m)$ provides a  geometric decomposition of the Boolean $\SQS(2^m)$ into resolvable $2$-$(2^m,4,3)$ designs. This construction is explicitly described
by Lu~\cite{Lu}, see Proposition~2.2, Lemma~3.1 and Corollary~3.2 therein. In other words, Lu's work implies a simple and explicit proof of the existence of a $(2,3)(1,1)$-doubly resolvable $\SQS(2^m)$, although he uses these designs to construct uniform pairings within quadruples.

The purpose of this paper is to prove the $(2,3)(1,1)$-double resolvability of the Boolean $\SQS(2^m)$ for odd $m$ by means of coding theory. To be specific, we
express the corresponding double resolution through
binary codes and their BCH syndromes. Write $F=\F_q$, $q=2^m$, and
index binary coordinates by $F$. For a word $c=(c_x)_{x\in F}$, put
$S_j(c)=\sum_x c_xx^j$. The extended Hamming code is characterized by
\begin{equation*}%\label{eHamming}
 \cH=\left\{c \in \F_2^F:\sum_xc_x=0,\ S_1(c)=0\right\},
\end{equation*}
whose minimum codewords support the Boolean  $\SQS(q)$.
We consider the subcodes
\begin{equation}\label{eq:intro-code}
 \cC_\lambda=\{c\in\cH:S_5(c)^3=\lambda S_3(c)^5\},
 \qquad
 \lambda\in\Lambda:=
 \left\{\frac{(t^2+t+1)^3}{t^2(t+1)^2}:t\in F\setminus\{0,1\}\right\}.
\end{equation}
Their weight-four supports give $(q-2)/6$ many $2$-$(q,4,3)$ designs. Within a
fixed $\cC_\lambda$, prescribing a nonzero cubic syndrome determines
a single coset of an extended BCH code
\[
 \cK=\{c\in\cH:S_3(c)=S_5(c)=0\},
\]
whose weight-four supports form one parallel class. Thus 
these constituent $2$-$(q,4,3)$ designs are resolvable. This provides the double resolution of the Boolean  $\SQS(q)$.

The rational function in~\eqref{eq:intro-code} is a
specialization of the Dickson rational invariant that separates scalar
orbits of additive subgroups, see Campbell, Chuai, Shank and
Wehlau~\cite[Section~2]{CCSW} for details. %Homogeneous ratios of cubic and quintic BCH syndromes also occur in the permutation-decoding method of Lipnitsky and Konopelko~\cite[Section~4]{LK}. 
We use these invariants
to identify the geometric block sets with the weight-four supports
of~\eqref{eq:intro-code}, including an explicit correspondence for their
parallel classes. %The geometric partition and the invariant are therefore part of the input to this description.

For $q=2^m$ with odd $m\ge5$, we prove that every $\cC_\lambda$ has parameters
$(q,2^{q-2m-1},4)$ and has pairwise intersection exactly
$\cK$ with parameters $[q,q-3m-1,8]$. 
%The comparison with even dimension requires distinguishing two kinds of partitions. 
For even $m\ge4$, the classical Preparata construction partitions the entire
extended Hamming code into binary vector translates; its nonzero
translates supply the $2$-$(2^m,4,1)$ constituents of a
$(2,1)(1,1)$-double resolution of the Boolean $\SQS(2^m)$~\cite{Baker,BLW}. Our family
$\{\cC_\lambda:\lambda\in\Lambda\}$, for odd $m\ge5$, has a common 
subcode $\cK$ and partitions only the weight-four supports of $\cH$. Nevertheless, each fixed
$\cC_\lambda$ also admits a partition of $\cH$ into $q$ vector
translates. We give their equations and show that all nonzero translate
classes have weight-four supports forming resolvable $1$-designs but not
$2$-designs. %This makes the relationship with Preparata translates precise without identifying these two different block decompositions.

Finally, observe that the code $\cK$ supports a 
$3$-design at every nonzero weight, which has been shown in~\cite{Ding2018}. We investigate further 3-designs related with $\cK$.
Identify $F$ as an $m$-dimensional vector space over $\F_2$. Then all affine \(3\)-flats of $F$ produce a $3$-design, which is proved in this paper to be a subdesign of the support design at weight eight in $\cK$. The relationship between the blocks and affine planes is also characterized. Finally, our study culminates in establishing several classes of doubly resolvable 
3-designs with block size eight.

The rest of the paper is organized as follows. Section~\ref{sec:prelim} gives  preliminaries on  designs and resolutions, coding definitions,  scalar orbits and Dickson invariant.
Sections~\ref{sec:geometry} and~\ref{sec:coding} establish the geometric
and coding constructions separately. Their correspondence is proved in
Section~\ref{sec:equivalence} and translate partitions of extended Hamming code are also established there. Section~\ref{beyond} 
studies more doubly resolvable 
3-designs related to the code $\cK$.  Section~\ref{sec:conclusion} concludes.

\section{Preliminaries}\label{sec:prelim}

Throughout the paper, unless stated otherwise, we adopt the following notation and convention:
\begin{itemize}
\item $m\ge3$ is odd, $q=2^m$,
$F=\F_q$, and $F^*=F\setminus\{0\}$. 

\item All codes are binary.

\item For $B\subseteq F$, write $\mathbf1_B$ for
its incidence vector.

\item The coordinates of a word of length $q$ are always 
labeled by elements of the field $F$. 

\item A word $c$ of length $q$ has the coordinate expression $c=(c_x)_{x\in F}$.

\item A subspace means an $\F_2$-subspace of $F$, regarded as an $m$-dimensional vector space over $\F_2$.

\item The Gaussian binomial coefficient  $$\left[v \atop m \right]_q = \frac{(q^v-1)(q^{v-1}-1) \cdots (q^{v-m+1}-1)}{(q^m-1)(q^{m-1}-1) \cdots (q-1)}$$  enumerates all $m$-dimensional subspaces of a $v$-dimensional space over $\F_q$.

\end{itemize}

\subsection{Designs and resolutions}

 A {\em $t$-$(v,k,\lambda)$ design} is a pair $(X,\mathcal B)$, where
$X$ is a set of $v$ {\em points} and $\mathcal B$ is a set of $k$-subsets of $X$,  called {\em blocks}, satisfying that every
$t$-subset of $X$ is contained in exactly $\lambda$ blocks. The parameters $t$ and $\lambda$ are referred to as {\em strength} and {\em index} respectively. A $t$-design is {\em simple} if it does not contain repeated blocks. A {\em parallel class}
is a set of pairwise disjoint blocks whose union is $X$. The design is {\em resovable} if its blocks can be partitioned into parallel classes. A 3-$(v,4,1)$ is the well-known {\em Steiner quadruple system} $\SQS(v)$. For a positive
integer $\mu$,  an $\SQS(v)$  $(X,\mathcal B)$ is {\em $(2,\mu)(1,1)$-doubly resolvable} if its blocks can be partitioned into resolvable $2$-$(v,4,\mu)$ designs. To be specific, it has
 a {\em $(2,\mu)(1,1)$-double resolution}, which
consists of partitions
\begin{equation*}\label{eq:double-definition}
 \mathcal B=\bigsqcup_{i\in I}\mathcal D_i,
 \qquad
 \mathcal D_i=\bigsqcup_{j\in J_i}\mathcal P_{i,j}\quad (i\in I),
\end{equation*}
where every $(X,\mathcal D_i)$ is a $2$-$(v,4,\mu)$ design and every
$\mathcal P_{i,j}$ is a parallel class.

 Define the quadruple system
\begin{equation}\label{eq:boolean}
 \mathcal B(F)=
 \left\{\{x_1,x_2,x_3,x_4\}\subseteq F:
 |\{x_1,x_2,x_3,x_4\}|=4,\quad x_1+x_2+x_3+x_4=0\right\}.
\end{equation}
Three distinct elements $x_1,x_2,x_3$ have the unique completion
$x_4=x_1+x_2+x_3$, which is different from each of them. Consequently, $(F,\mathcal B(F))$ is an $\SQS(q)$ and is called the {\em Boolean Steiner quadruple system}. The following is immediate:
\begin{equation}\label{eq:counts}
 |\mathcal B(F)|=\frac{q(q-1)(q-2)}{24},
 \qquad
|\{U\le_{\F_2}F:\dim_{\F_2}U=2\}|=\begin{bmatrix}m\\2\end{bmatrix}_2=\frac{(q-1)(q-2)}6.
\end{equation}
%In the second equality we use the Gaussian binomial coefficient. %count follows by counting ordered bases; a binary two-dimensional space has six ordered bases.

\subsection{Binary codes, parity-check equations, and syndromes}

We use the standard coding-theoretic terminology of~\cite{HP}.  All codes in this paper are binary. Let $X$ be a set indexing the coordinates of a word (vector) of length $|X|$.
For a word $c=(c_x)_{x\in X}\in\F_2^X$, its {\em support}
and {\em (Hamming) weight} are 
\[
 \supp(c)=\{x\in X:c_x=1\},\qquad \wt(c)=|\supp(c)|.
\]
The {\em (Hamming) distance} is $d(c,c')=\wt(c+c')$. A {\em binary code} is a
subset $D\subseteq\F_2^X$. Its minimum distance $d(D)$ is the least
distance between distinct codewords. We write it as an $(n,M,d)$ code when
$|X|=n$, $|D|=M$, and the minimum distance is $d$.  A code of minimum distance $d$ corrects up to
$\lfloor(d-1)/2\rfloor$ errors. A {\em linear code}
is an   $\F_2$-subspace of $\F_2^X$. An $[n,k,d]$ code denotes a linear code of length $n$, dimension
$k$ and minimum distance $d$.  We use the notation
\[
 {\cal B}_w(D)=\{\supp(c):c\in D,\ \wt(c)=w\}
\]
for a linear (or nonlinear) code $D$. If $(X,{\cal B}_w(D))$ forms a $t$-design, we say that the weight-$w$ codewords {\em support} a $t$-design and the design is called a {\em support design}. 

The {\em dual} of a linear code $C\le\F_2^X$ is
\[
 C^\perp=\left\{u\in\F_2^X:
       \sum_{x\in X}u_xc_x=0\text{ for every }c\in C\right\}.
\]
A {\em generator matrix} has rows forming a basis of $C$. A {\em parity-check
matrix} $H$ has rows forming a basis of $C^\perp$ and thus satisfies
$C=\{c:Hc^{\mathsf T}=0\}$. A \emph{binary check} is a linear
functional $c\mapsto\sum_{x\in X}h_xc_x$ with $h\in C^\perp$;
the associated parity-check equation is the equation $\sum_{x\in X}h_xc_x=0$.
The {\em syndrome} of a word 
is the vector of values of the chosen checks. In particular, the
syndrome with respect to $H$ is $Hc^{\mathsf T}$.

More generally, let $D\le\F_2^X$ be a binary linear code and
let $V$ be a finite-dimensional vector space over $\F_2$. An
$\F_2$-linear map $\tau:D\to V$ is a {\em syndrome map} for the subcode
$C=\ker\tau$.  A binary check could be generalized to a field-valued check, which is a map to an extension field of $\F_2$, or to a product of such
fields.  Such an example will be displayed in  Lemma~\ref{lem:bch}.
%A field-valued check can be represented by binary checks after a choice of binary basis. 
%For example, the syndrome map in Lemma~\ref{lem:bch} has
%$D=\cH$, $V=F\times F$, and $\tau(c)=(S_3(c),S_5(c))$, where
%$\dim_{\F_2} V=2m$. The nonempty fibres of $\tau$ are precisely the
%cosets of $C$ in $D$, because
%\begin{equation}\label{eq:syndrome-coset-criterion}
% \tau(c)=\tau(c')\quad\Longleftrightarrow\quad c+c'\in C.
%\end{equation}
%Indeed, if $v\in\tau(D)$ and $c_0\in D$ satisfies $\tau(c_0)=v$,
%then $\tau^{-1}(v)=c_0+C$. Every nonempty fibre therefore has $|C|$
%elements, and there are $|D|/|C|$ such fibres. Two distinct words in
%the same fibre have distance at least $d(C)$. If $\tau$ is surjective,
%all $|V|$ fibres are nonempty.

 For any binary code $D$ and word $a$, the codeword {\em translate} is
$a+D=\{a+c:c\in D\}$. If $D$ is linear, this is a coset. Codeword translation
is different from translation of coordinate labels.  On
coordinates indexed by $F$,  the coordinate permutation
$T_b$ is defined by $(T_bc)_x=c_{x+b}$, and
$T_b\mathbf1_B=\mathbf1_{b+B}$. Both operations preserve Hamming
distance, but they act in different ways.
%
%For later use, let ${\cal C}$ be a binary code with minimum distance  eight. Then a translate of ${\cal C}$  contains weight-four words with pairwise disjoint
%supports. Indeed, two such words $c,c'$ satisfy
%\begin{equation}\label{eq:weight-four-distance}
% d(c,c')=8-2|\supp(c)\cap\supp(c')|.
%\end{equation}
%Thus a translate may contain words of weight four while its minimum
%distance is 8: distance between codewords and weight measured
%from the ambient zero word are different quantities.

{\em Puncturing} a code means deleting one fixed coordinate from every codeword of the code. The 
{\em (parity) extension} of a binary code $C\le\F_2^n$ appends the uniquely
determined coordinate $c_\infty=\sum_{i=1}^nc_i$, so that every
extended word has even weight. The extension preserves dimension. 
If the original code has parameters $[n,k,d]$ with odd minimum distance $d$, its 
extension has parameters $[n+1,k,d+1]$.

\subsection{Primitive BCH codes and power-sum checks}

Let $n=2^m-1$.
Identify a word $u=(u_0,\ldots,u_{n-1})\in\F_2^n$ with a polynomial
$u(x)=\sum_{i=0}^{n-1}u_ix^i$ modulo $x^n-1$. A linear code is
{\em cyclic} if it is invariant under the cyclic shift of coordinates.
Equivalently, a cyclic code $C$ is an ideal generated by  a monic polynomial $g(x)$ of minimum degree in $C$, which is called the  {\em generator polynomial}. It is a divisor
of $x^n-1$. The dimension of $C$ is $n-\deg g(x)$.

 Choose a primitive element $\alpha\in F$. For an integer $j$, let $M_j(x)$ be the minimal polynomial of
$\alpha^j$ over $\F_2$. The {\em primitive narrow-sense binary BCH
(Bose--Chaudhuri--Hocquenghem) code} of {\em designed distance} $\delta$ is a cyclic code with 
 generator polynomial
\begin{equation*}%\label{eq:bch-definition}
 g(x)=\operatorname{lcm}
       \bigl(M_1(x),\ldots,M_{\delta-1}(x)\bigr).
\end{equation*}
Equivalently, its codewords satisfy
$u(\alpha^j)=0$ for $1\le j\le\delta-1$.
The term \emph{primitive} refers to the length $2^m-1$; \emph{narrow-sense}
means that the consecutive defining exponents start at one.
The well-known BCH bound gives minimum distance at least $\delta$. Thus the designed
distance is a guaranteed lower bound on the actual minimum
distance.
We call the parity extension of this code an extended BCH code.

The binary {\em cyclotomic coset} containing $j$ modulo $n$ is
\[
 C_j=\{2^\ell j\pmod n:\ell\ge0\}.
\]
Its elements index the conjugates of $\alpha^j$, so that
$M_j(x)=\prod_{r\in C_j}(x-\alpha^r)$ and
$\deg M_j(x)=|C_j|$. For a polynomial $u(x)$ with binary coefficients, it is clear that
\begin{equation}\label{eq:binary-frobenius-checks}
 u(\alpha^{2j})=u(\alpha^j)^2.
\end{equation}
%Consequently, at designed distance seven the six checks with
%exponents $1,\ldots,6$ are equivalent to the three field-valued
%checks with exponents $1,3,5$.

For a word with coordinates indexed by $F$, define 
\begin{equation}\label{eq:moment-check-definition}
 \pi(c)=\sum_{x\in F}c_x\in\F_2,\qquad
 S_j(c)=\sum_{x\in F}c_xx^j\in F\quad(j\ge1).
\end{equation}
We call $\pi$  the {\em parity check} and $S_j$ the {\em $j$-th power-sum check} (or moment check). In particular, $S_1,S_3,S_5$
are the first, cubic and quintic checks, respectively.  For an incidence vector $\mathbf1_B$, the value is
$S_j(\mathbf1_B)=\sum_{x\in B}x^j$. All sums are taken in the finite
field $F$.

The functions $\pi$ and $S_j$ are $\F_2$-linear, since the
coefficients $x^j$ are fixed and the variables are the binary symbols
$c_x$. In characteristic two,
$
 S_j(c)^2=\sum_{x\in F} c_x^2 x^{2j}=S_{2j}(c).
$
In particular,  as functions we use the following frequently: \begin{equation*}%\label{power}
	S_2(c)=S_1(c)^2,\qquad S_4(c)=S_1(c)^4, \qquad S_6(c)=S_3(c)^2.
	\end{equation*}
%Consequently the six root checks for designed distance seven reduce to $S_1=S_3=S_5=0$ after the coordinates are indexed by $F^*$.
To interpret a field-valued check as a collection of binary parity
checks, fix a basis $\eta_1,\ldots,\eta_m$ of $F$ over $\F_2$ and
write $x=\sum_{r=1}^m x_r\eta_r$, with $x_r\in\F_2$. Then
\begin{equation}\label{eq:binary-first-moment}
 S_1(c)=0
 \quad\Longleftrightarrow\quad
 \sum_{x\in F}c_xx_r=0
 \quad\text{for }1\le r\le m.
\end{equation}
The same argument applies to $S_j$ by expanding $x^j$ in the chosen
basis. Thus every field-valued equation $S_j(c)=0$ represents $m$
binary parity-check equations, not necessarily independent.
%For $j=1$ and $c=\mathbf1_B$, these equations are simply $\sum_{x\in B}x=0$. 
%
%The absolute trace is
%\[
% \Tr_{F/\F_2}(a)=a+a^2+\cdots+a^{2^{m-1}}.
%\]
%The pairing $(a,b)\mapsto\Tr_{F/\F_2}(ab)$ is nondegenerate.
%Consequently, every binary linear functional on $F$ has the form
%$b\mapsto\Tr_{F/\F_2}(ab)$ for a unique $a\in F$. This allows
%field-valued check equations to be written as binary trace checks.

\subsection{Scalar orbits and the Dickson invariant}

Take a linear $i$-dimensional subspace $U\le_{\F_2}F$ and let $b\in F$. The coset $b+U$
is called an {\em affine $i$-flat} and $U$ is its \emph{direction subspace} or simply {\em direction}. An affine $2$-flat is usually called an {\em affine plane}. Given an affine flat $B=b+U$, its
direction is uniquely determined, namely, $U=B+x=\{y+x:y\in B\}$,
for any $x\in B$. Two affine
flats are parallel precisely when their direction subspaces
coincide. The distinct cosets of a fixed $U$ partition $F$, so a
two-dimensional direction gives a parallel class of $q/4$
affine planes. A {\em scalar orbit} of directions is a family
$\{aU:a\in F^*\}$, where $U$ is a direction. %, where multiplication by $a$ is a binary linear automorphism of $F$.

For $t\in F\setminus\{0,1\}$, define throughout
\begin{equation}\label{eq:orbit}
 [t]=\left\{t,1+t,t^{-1},(1+t)^{-1},
                 \frac{t}{1+t},\frac{1+t}{t}\right\},
 \qquad U_t=\{0,1,t,1+t\}.
\end{equation}

\begin{lemma}\label{lem:orbits} The following hold:
\begin{itemize}
\item The sets $[t]$ partition $F\setminus\{0,1\}$ into six-element orbits.
\item  $U_t$ and $U_{t'}$ are scalar multiples of one another if and
only if $t'\in[t]$. 
\item The scalar stabilizer  $G_U=\{a\in F^*:aU=U\}$ is trivial, where $U$ is a
two-dimensional subspace of $F$.
\end{itemize}
\end{lemma}
\begin{proof}
The maps $t\mapsto1+t$ and $t\mapsto t^{-1}$ generate the six
fractional linear transformations in~\eqref{eq:orbit}. Their group is
isomorphic to $S_3$. The three involutions $t\mapsto 1+t$,
$t\mapsto t^{-1}$ and $t\mapsto t/(1+t)$ have no fixed point in
$F\setminus\{0,1\}$. Take a fixed point of either of the remaining two
nonidentity transformations, $t\mapsto (1+t)^{-1}$ and
$t\mapsto (1+t)/t$.  Then the fixed points satisfy $t^2+t+1=0$. Such a point
would generate $\F_4$, which is not a subfield of $F$ because
$m$ is odd. Thus every orbit has size six.

A two-dimensional subspace  $U_t$ has six  ordered bases $(u,v)$. The ratios  $v/u$
 are precisely the elements of $[t]$. If $aU_t=U_{t'}$, then
$(a^{-1},a^{-1}t')$ is an ordered basis of $U_t$, so $t'\in[t]$.
Conversely, normalizing any ordered basis of $U_t$ produces a scalar
multiple equal to $U_{t'}$ for the corresponding ratio $t'$.

Let $G_U=\{a\in F^*:aU=U\}$. It is immediately checked that  $|G_U|$ divides $3$. It also divides $q-1$, which is not
divisible by $3$ for odd $m$. Therefore $G_U=\{1\}$.
\end{proof}

Define
\begin{equation}\label{eq:J}
 J(t)=\frac{(t^2+t+1)^3}{t^2(t+1)^2},
 \qquad \Lambda=J(F\setminus\{0,1\}).
\end{equation}
For a basis $(u,v)$ of a binary two-dimensional space, the {\em rank-two Dickson
invariants} are $d_{1,2}=u^2+uv+v^2$ and $d_{2,2}=uv(u+v)$.
Thus $J(t)=d_{1,2}(1,t)^3/d_{2,2}(1,t)^2$ is the invariant
of~\cite[Section~2]{CCSW} in characteristic two. %The next proof also gives its precise fibres over $F$.

\begin{lemma}\label{lem:J}
For $t,t'\in F\setminus\{0,1\}$, one has $J(t)=J(t')$ if and only
if $t'\in[t]$. In particular,
\[
 |\Lambda|=\frac{q-2}{6},\qquad 0\notin\Lambda.
\]
\end{lemma}
\begin{proof}
Substitution shows that $J(1+t)=J(t)=J(t^{-1})$. Hence $J$ is
constant on each orbit $[t]$. For fixed $\lambda$, the equation
$J(t)=\lambda$ is
\begin{equation}\label{eq:sextic}
 (t^2+t+1)^3+\lambda t^2(t+1)^2=0.
\end{equation}
It has degree six. Once it has a root in $F\setminus\{0,1\}$, it
has all six distinct elements of that root's orbit and can have no
further roots. The first assertion then follows. We have $J(t)\ne0$ since $F$ has no
copy of $\F_4$.
\end{proof}

\section{The geometric construction}\label{sec:geometry}
For $q=2^m$ with odd $m\ge 3$, Xu, Bao and Ji~\cite{XBJ} contributed a combinatorial proof  of the existence of $(2,3)(1,1)$-doubly resolvable  $\SQS(q)$. 
In this section we give a complete  description of the explicit construction of the double resolution of the Boolean $\SQS(q)$, which has been shown
in~\cite[Proposition~2.2 and Section~3]{Lu}. The construction makes use of the {\em affine group} \begin{equation}\label{AGL}
\AGL(1,q)=\{x\mapsto ax+b:a\in F^*,\ b\in F\}.
\end{equation} It is a doubly transitive group. To be specific, For any ordered pairs
of distinct points $(x,y)$ and $(x',y')$ in $F$, the affine map $x\mapsto ax+b$ with
$a=(y'+x')/(y+x)$ and $b=x'+ax$ sends the first pair to the
second. Hence AGL$(1,q)$ is  doubly transitive on $F$.

\begin{construction}\label{con:geometry}
Choose a set $T$ containing one representative of each orbit $[t]$, $t\in F\setminus\{0,1\}$.
For $t\in T$ and $a\in F^*$, set
\begin{equation}\label{eq:geometric-classes}
 \begin{split}
 U_{t,a}&=aU_t=a\{0,1,t,1+t\},\\
 \mathcal P_{t,a}&=\{b+U_{t,a}:b\in F\},\\
 \mathcal D_t&=\bigcup_{a\in F^*}\mathcal P_{t,a}.
 \end{split}
\end{equation}
Here $\mathcal P_{t,a}$ is a set of distinct cosets, no multiplicity counted.
\end{construction}

This geometric construction displays exactly the double resolution of the  Boolean $\SQS(q)$.
\begin{theorem}%[Scalar-orbit double resolution]
	\label{thm:geometry}
Construction~\ref{con:geometry} gives
\begin{equation}\label{eq:geom-resolution}
 \mathcal B(F)=\bigsqcup_{t\in T}\mathcal D_t,
 \qquad
 \mathcal D_t=\bigsqcup_{a\in F^*}\mathcal P_{t,a}\quad (t\in T).
\end{equation}
Each $\mathcal P_{t,a}$ is a parallel class of $q/4$ blocks.
Each $(F,\mathcal D_t)$ is a $2$-$(q,4,3)$ design with
$q(q-1)/4$ blocks and $q-1$ parallel classes. Therefore, the Boolean $\SQS(q)$ is $(2,3)(1,1)$-doubly resolvable. %There are $(q-2)/6$ such designs.
\end{theorem}
\begin{proof}
Let $U$ be any  two-dimensional subspace (as a direction) with an
ordered basis $(u,v)$. Then $U=uU_{v/u}$, with $v/u\notin\{0,1\}$.
Choose the representative $t\in T$ of $[v/u]$. By
Lemma~\ref{lem:orbits}, $U_{v/u}$ is a scalar multiple of $U_t$,
so $U=aU_t$ for some $a\in F^*$. If $aU_t=a'U_{t'}$ for
$t,t'\in T$, that lemma first gives $t'=t$. Then, since
$(a'/a)U_t=U_t$ has trivial scalar stabilizer, one has $a'=a$.
Thus all directions are enumerated once by $(t,a)$.

The additive cosets of a fixed direction partition $F$, so each
$\mathcal P_{t,a}$ is a parallel class of size $q/4$. Every affine
plane $B=b+U$ has a unique direction, recovered as $B+x$ for any
$x\in B$. Consequently distinct directions give disjoint sets of
blocks, and their union is  $\mathcal B(F)$. This proves
both disjointness assertions in~\eqref{eq:geom-resolution}.

Fix a $t\in T$, fix distinct points $x,y$ and put $d=x+y\ne0$. The pair $\{x,y\}$
is contained in a coset of $aU_t$ precisely when $d\in aU_t$.
Since the nonzero elements of $U_t$ are $1,t,1+t$, one has that $d\in aU_t$ for
exactly the three distinct scalars
\[
 a=d,\qquad a=d/t,\qquad a=d/(1+t).
\]
For each such direction, exactly one coset contains the pair $\{x,y\}$. Thus each $(F,\mathcal D_t)$ is a $2$-$(q,4,3)$ design.
 Lemma~\ref{lem:orbits} gives $|T|=(q-2)/6$ and hence
the double resolution follows  immediately.
\end{proof}

\section{The coding construction}\label{sec:coding}

\subsection{Two linear codes}

Using the parity check and power-sum checks in~\eqref{eq:moment-check-definition},
we define the code $\cH$  and define a subcode $\cK$ by
\begin{equation}\label{BCH}
\cH=\{c:\pi(c)=0,\ S_1(c)=0\},\qquad
 \cK=\{c\in\cH:S_3(c)=S_5(c)=0\}.
\end{equation}
%and abbreviate $A=S_3$, $B=S_5$.
Indeed, $\cH$ is the extended Hamming code with parameters $[q,q-m-1,4]$. The reason is as follows.

 By~\eqref{eq:binary-first-moment}, the equation $S_1(c)=0$ consists
of $m$ binary checks. Their coefficient columns run through all
vectors in $\F_2^m$, so these checks yield that the parity-check matrix has rank at least $m$. The parity
check is independent of them. The $m$ rows for $S_1$ contain an identity matrix
on the coordinates $\eta_1,\ldots,\eta_m$; adjoining the parity
row and the column at $0$ produces a nonsingular $(m+1)\times
(m+1)$ submatrix. The parity-check matrix has rank  $m+1$, so
$\dim\cH=q-m-1$.

Every codeword of $\cH$ has even weight. A weight-two codeword with
distinct support elements $x,y$ would require $x+y=0$, which
is impossible. Its weight-four codewords are exactly the incidence
vectors of the four-subsets whose point sum is zero, namely the
affine planes in~\eqref{eq:boolean}. So the minimum distance $d(\cH)=4$. Puncturing coordinate zero leaves the binary
Hamming code. 

Accordingly, we summarize parameters of the extended Hamming code and its relation with the Boolean SQS as follows:
\begin{equation}\label{eq:hamming}
 \cH: [q,q-m-1,4],\qquad \Bfour(\cH)=\mathcal B(F).
\end{equation}

The following lemma concerns the cubic and quintic syndromes of  affine planes. In particular, it shows that the 
translation of a 2-dimensional  subspace does not change the two syndrome values. 

\begin{lemma}\label{lem:moments}
Let $U=\{0,u,v,u+v\}$, where $u,v$ are two  distinct nonzero element in $F$. Put
\[
 s=uv(u+v),\qquad h=u^2+uv+v^2.
\]
For every $b\in F$,
\begin{equation}\label{eq:moments}
 S_3(\mathbf1_{b+U})=s\ne0,\qquad
 S_5(\mathbf1_{b+U})=sh,\qquad
 \prod_{w\in U}(x+w)=x^4+hx^2+sx.
\end{equation}
If $c$ is an incidence vector of an affine plane $P$ with a syndrome pair $(S_3(c),S_5(c))=(s,z)$ with $s\ne0$, then exactly one two-dimensional direction of $P$ is determined, namely, the
root set of $x^4+{z\over s}x^2+sx$.
\end{lemma}
\begin{proof} Expansion the product  in characteristic two readily yields 
	$\prod_{w\in U}(x+w)=x^4+hx^2+sx.$
Direct expansion
also gives
\begin{align*}
 S_3(\mathbf1_{b+U})&=(b+u)^3+(b+v)^3+(b+u+v)^3
                 =uv(u+v)=s,\\
 S_5(\mathbf1_{b+U})&=(b+u)^5+(b+v)^5+(b+u+v)^5
                 =uv(u^3+v^3)=sh.
%Here $u^3+v^3=(u+v)(u^2+uv+v^2)$. 
\end{align*}

Finally let $(S_3(c),S_5(c))=(s,z)$, where $c$ is an incidence vector of an affine plane $P$. Then its direction $U$ is uniquely determined, namely $U=x+B$ for any $x\in B$. By (\ref{eq:moments}), $U$ is the root set of $x^4+{z\over s}x^2+sx$.  
\end{proof}

Now we determine the parameters of the code $\cK$, as an extension of a BCH code.
\begin{lemma}%[Identification and parameters of the BCH code]
	\label{lem:bch} The following hold:
	\begin{itemize}
\item For odd $m\ge5$, puncturing $\cK$ at coordinate zero gives the
primitive narrow-sense binary BCH code of designed distance seven,
with parameters $[q-1,q-3m-1,7]$. Consequently, $\cK$ is its
parity extension and has parameters $[q,q-3m-1,8]$.
\item  For odd $m\ge5$, the binary linear syndrome map
\[
\sigma=(S_3,S_5):\cH\longrightarrow F\times F,\qquad c\longmapsto (S_3(c),S_5(c))
\]
is surjective and has kernel $\cK$. 
\item For $m=3$, 
$\cK$ is an $[8,1,8]$ code and
$
\sigma(\cH)=\{(s,s^4):s\in\F_8\}.
$	\end{itemize}

\end{lemma}
\begin{proof}
Let $n=q-1$. Take a primitive element $\alpha\in F$.
Order the nonzero coordinates as $1,\alpha,\ldots,\alpha^{n-1}$.
For a punctured word $u=(c_{\alpha^i})_{i=0}^{n-1}$, set $
 f_u(x)=\sum_{i=0}^{n-1}c_{\alpha^i}x^i.
$
Note that the coordinate zero is  removed, which contributes zero to every positive power
sum. Hence
\[
 S_j(c)=f_u(\alpha^j)\qquad(j\ge1).
\]
By~\eqref{eq:binary-frobenius-checks}, the equations
$S_1(c)=S_3(c)=S_5(c)=0$ are equivalent to
$f_u(\alpha^j)=0$ for $j=1,\ldots,6$. Conversely, every binary
word satisfying these six root conditions has a unique parity
extension in $\cK$. Thus the punctured code is exactly the
primitive narrow-sense BCH code %in~\eqref{eq:bch-definition}
with designed distance $\delta=7$.

Suppose first that \(m\ge5\) is odd, and also \(n=2^m-1\). Since \(m\) is odd, \(2^m\equiv -1\pmod 3\) and $\gcd(3,n)=1$. If \(5\mid n\), then \(4=\operatorname{ord}_5(2)\mid m\), a contradiction. Hence  we have also
$\gcd(5,n)=1.$
Thus, for each \(j\in\{1,3,5\}\), the size of the binary cyclotomic coset \(C_j\) equals \(\operatorname{ord}_n(2)\). Since \(2^m\equiv1\pmod n\), whereas \(0<2^\ell-1<n\) for \(1\le\ell<m\), we obtain
\[
|C_1|=|C_3|=|C_5|=m.
\]

We next show that the three cyclotomic cosets are pairwise disjoint. Identify a number $a$ less than $q$ with its \(m\)-digit binary representation $(a_i)_{i=0}^{m-1}$. Multiplication by \(2\) modulo \(n\) cyclically shifts the \(m\)-digit binary representation, and hence preserves binary weight. Since \(1\) has binary weight one, whereas \(3\) and \(5\) have binary weight two, \(C_1\) is disjoint from \(C_3\) and \(C_5\). Moreover, the two nonzero digits of \(3\) have cyclic gaps \(1\) and \(m-1\), while those of \(5\) have cyclic gaps \(2\) and \(m-2\). These gap pairs are different for \(m\ge5\), so no cyclic shift of the binary representation of \(3\) equals that of \(5\). Hence \(C_3\cap C_5=\varnothing\).

It follows that the generator polynomial of $\cK$ is
\[
 g(x)=M_1(x)M_3(x)M_5(x),\qquad \deg g(x)=3m.
\]
Thus the punctured code has dimension $q-1-3m$, so the parity extension $\cK$
has the same dimension. The BCH bound gives distance at least seven
before extension. Thus $\cK$ has minimum distance at least eight. Choose a
 two-dimensional subspace $U\le F$ and an element $b\notin U$.
By Lemma~\ref{lem:moments}, $U$ and $b+U$ are disjoint and have
the same cubic and quintic syndromes. Their union therefore has
incidence vector in $\cK$ of weight eight. It contains zero, so
puncturing this codeword gives weight seven. This proves both exact
minimum distances. Then all the parameters of $\cK$ and the punctured code are determined as stated.

Since $\ker\sigma=\cK$, rank--nullity theorem and~\eqref{eq:hamming}
give
\[
 \dim_{\F_2}\sigma(\cH)
 =(q-m-1)-(q-3m-1)=2m=\dim_{\F_2}F\times F.
\]
Thus $\sigma$ is surjective.

When $m=3$, the cosets $C_1$ and $C_3$ are disjoint of size
three, while $C_5=C_3$. The punctured code has generator polynomial
$M_1(x)M_3(x)=(x^7-1)/(x-1)$ and is the $[7,1,7]$ repetition code.
Its parity extension is $[8,1,8]$. Moreover, $x^{12}=x^5$ on
$\F_8$, and hence $ S_5(c)=S_3(c)^4$ for every binary word. The map
$S_3:\cH\to\F_8$ has kernel $\cK$ and rank $4-1=3$, so it is
surjective. This gives the asserted image of $\sigma$.
\end{proof}

\subsection{Codes defined by a syndrome equation}

Since $m$ is odd, $q\equiv2\pmod3$ and thus $\gcd(3,q-1)=1$.
Since $F^*$ is cyclic of order $q-1$, cubing is bijective on $F^*$
and fixes zero; thus it permutes $F$. Let
\begin{equation}\label{eq:exponent}
 e=\frac{q+4}{3},\qquad \rho_\lambda=\lambda^{1/3},
\end{equation}
where $\lambda^{1/3}$ denotes the unique cube root in $F$.

An equation of the cubic and quintic syndromes is employed to define desirable binary codes.

\begin{construction}%[]
	\label{con:coding}
For $\lambda\in\Lambda$ in (\ref{eq:J}), define
\begin{equation*}\label{eq:code}
 \cC_\lambda=\{c\in\cH: S_5(c)^3=\lambda  S_3(c)^5\}.
\end{equation*}
For $s\in F$, using (\ref{eq:exponent}) defines
\begin{equation*}\label{eq:fibre}
 \cL_{\lambda,s}
 =\{c\in\cH: S_3(c)=s,\  S_5(c)=\rho_\lambda s^e\}.
\end{equation*}
%For $s\ne0$, put
%\begin{equation}\label{eq:code-classes}
% \Bfour(\cL_{\lambda,s})=\Bfour(\cL_{\lambda,s}),\qquad
% \Bfour(\cC_\lambda)=\Bfour(\cC_\lambda).
%\end{equation}
\end{construction}

Since $3e\equiv5\pmod{q-1}$, we have $ \cL_{\lambda,s}\subseteq \cC_\lambda$. Particularly $\cL_{\lambda,0}=\cK.$ Since \(\sigma=(S_3,S_5):\mathcal H\to F\times F\) is linear, surjective and has kernel \(\mathcal K\) by Lemma
\ref{lem:bch}, every nonempty fibre of \(\sigma\) is a coset of \(\mathcal K\) in \(\mathcal H\), that is, for \( s\in F\),
\[
\mathcal L_{\lambda,s}
=\sigma^{-1}(s,\rho_\lambda s^e)=c_0+\cK,
\]
 where $\sigma(c_0)=(s,\rho_\lambda s^e)$.
It then follows that the code has the disjoint decomposition
\begin{equation*}\label{eq:cosets}
 \cC_\lambda=\bigsqcup_{s\in F}\cL_{\lambda,s},
 \qquad \cL_{\lambda,0}=\cK.
\end{equation*}
%Each nonempty $\cL_{\lambda,s}$ is a coset of $\cK$. 

\begin{proposition}\label{prop:parameters}
For odd $m\ge5$ and $\lambda\in\Lambda$, the code $\cC_\lambda$ is a
nonlinear binary $(q,2^{q-2m-1},4)$ code. If $\lambda,\lambda'\in\Lambda$
are distinct, then
\begin{equation}\label{eq:intersections}
 \cC_\lambda\cap\cC_{\lambda'}=\cK.
\end{equation}
\end{proposition}
\begin{proof}
Surjectivity in Lemma~\ref{lem:bch} shows that  all $\cL_{\lambda,s}$ have size $2^{q-3m-1}$. Hence $$|\cC_\lambda|=q\cdot 2^{q-3m-1}=2^{q-2m-1}.$$ The code contains zero and is contained in $\cH$, so
its minimum distance is at least four. For $t$ with $J(t)=\lambda$ (see (\ref{eq:J})),
Lemma~\ref{lem:moments} gives
\[
 S_3(\mathbf1_{U_t})=t(t+1),\qquad
 S_5(\mathbf1_{U_t})=t(t+1)(t^2+t+1).
\]
Thus $\mathbf1_{U_t}\in\cC_\lambda$, so the minimum distance of $\cC_\lambda$ is four.

We next prove nonlinearity. The image of $\cC_\lambda$ under
$\sigma$ is the graph
\[
 %\Gamma_\lambda:=
 \sigma(\cC_\lambda)
    =\{(s,\rho_\lambda s^e):s\in F\}\subseteq F\times F
\]
of the function $f_\lambda(s)=\rho_\lambda s^e$.
Indeed, $ S_5(c)^3=\lambda  S_3(c)^5$ is equivalent to
$ S_5(c)=\rho_\lambda  S_3(c)^e$. %, since cubing is bijective and $3e=5+(q-1)$; the equivalence also holds when $ S_3(c)=0$.
This gives one inclusion in the displayed equality. Conversely,
surjectivity of $\sigma$ gives a codeword of $\cC_\lambda$ as the preimage of
$(s,\rho_\lambda s^e)$.

If $\cC_\lambda$ were a binary linear code, its image $\sigma(\cC_\lambda)$ under the
binary linear map $\sigma$ would be a binary subspace. For a graph
$\{(s,f(s)):s\in F\}$ with $f(0)=0$, closure under addition is
equivalent to $f(x+y)=f(x)+f(y)$ for all $x,y\in F$.
As $\rho_\lambda\ne0$, this would require $s\mapsto s^e$ to be
additive. 

We recall that, over a field of characteristic two, the monomial function \(s\mapsto s^e\), with \(1\le e<q\), is additive if and only if \(e\) is a power of two. Indeed, if \(e=\sum_{i\in I}2^i\) has at least two nonzero binary digits, then
$
(1+x)^e=\prod_{i\in I}(1+x^{2^i}),
$
so the coefficient of \(x^{2^j}\) is one for any \(j\in I\). Consequently,
$
p(x)=(x+1)^e+x^e+1
$
is a nonzero polynomial. Since \(\deg p(x)<e<q\), it cannot vanish at every element of \(F\), contradicting additivity. Conversely, if \(e=2^j\), additivity naturally follows.

In the present case $e=(2^m+4)/3<q$. If $e=2^j$, then
$3\cdot2^j=4(2^{m-2}+1)$, so $j=2$ and then $m=3$, contrary to $m\ge5$.
Thus the graph is not a binary subspace, proving that
$\cC_\lambda$ is nonlinear.

Finally, the two defining equations for a codeword in the intersection $\cC_\lambda\cap\cC_{\lambda'}$
give $(\lambda+\lambda')S_3(c)^5=0$. Hence $S_3(c)=0$, then $S_5(c)=0$, proving
\eqref{eq:intersections}.
\end{proof}

Now we establish the affine invariance of every code $\cC_\lambda$.

\begin{lemma}%[]
	\label{lem:affine}
For every odd $m\ge3$ and $\lambda\in\Lambda$, the code
$\cC_\lambda$ is invariant under  the coordinate-permutation group 
$\AGL(1,q)$ (see (\ref{AGL})).
\end{lemma}
\begin{proof}
For $a\in F^*$ and $b\in F$, let $g(x)=ax+b\in \AGL(1,q)$. Define
$(g\cdot c)_{g(x)}=c_x$. Since $a\ne0$, this is a coordinate
permutation, and in particular preserves weight. Reindexing the
sums by $g(x)$ gives $\pi(g\cdot c)=\pi(c)$ and
$S_1(g\cdot c)=aS_1(c)+b\pi(c)$. Hence $g$ fixes $\cH$.
In characteristic two the cubic and quintic expansions give
\begin{align*}
 S_3(g\cdot c)&=a^3S_3(c)+a^2bS_2(c)+ab^2S_1(c)+b^3\pi(c),\\
 S_5(g\cdot c)&=a^5S_5(c)+a^4bS_4(c)+ab^4S_1(c)+b^5\pi(c).
\end{align*}
For $c\in\cH$, all terms containing $\pi,S_1,S_2,S_4$ vanish,
as $S_2(c)=S_1(c)^2$ and $S_4(c)=S_1(c)^4$. Thus
\begin{equation}\label{eq:affine-moments}
 S_3(g\cdot c)=a^3 S_3(c),\qquad S_5(g\cdot c)=a^5 S_5(c).
\end{equation}
If $c\in\cC_\lambda$, then
\[
S_5(g\cdot c)^3=a^{15} S_5(c)^3
 =a^{15}\lambda  S_3(c)^5=\lambda S_3(g\cdot c)^5.
\]
 Therefore $g\cdot c\in\cC_\lambda$.
Since $g^{-1}$ is also an element of $\AGL(1,q)$, the reverse
inclusion follows, and $g\cdot\cC_\lambda=\cC_\lambda$.
\end{proof}

\begin{remark}%[Order eight]\label{rem:q8}
When $m=3$, Lemma~\ref{lem:J} gives $|\Lambda|=1$. The identities
$S_5=S_3^4$ and $S_3^{12}=S_3^5$ on $\F_8$ imply
\[
 \Lambda=\{1\},\qquad \cC_1=\cH:[8,4,4],\qquad \cK:[8,1,8].
\]
The eight fibres $\cL_{1,s}$ are the eight cosets of $\cK$ in
$\cH$. The zero coset consists of the zero and all-one words.
Each nonzero coset consists of two complementary weight-four
words: nonzero words of $\cH$ outside the repetition code have
weight four, since weights two and six are excluded by $\cH$
and complementation. Thus the code resolution below includes
$m=3$, although the parameter formula and nonlinearity in
Proposition~\ref{prop:parameters} do not.
\end{remark}

\subsection{The double resolution from BCH cosets}
Now we are in a position to present the double resolution of the Boolean $\SQS(q)$. % in the language of coding theory.
\begin{theorem}
	\label{thm:coding}
For every odd $m\ge3$, Construction~\ref{con:coding} gives
\begin{equation}\label{eq:code-resolution}
 \mathcal B(F)=\bigsqcup_{\lambda\in\Lambda}\Bfour(\cC_\lambda),
 \qquad
 \Bfour(\cC_\lambda)=\bigsqcup_{s\in F^*}\Bfour(\cL_{\lambda,s}).
\end{equation}
Every $\Bfour(\cL_{\lambda,s})$ is a parallel class of $q/4$ blocks.
Every $(F,\Bfour(\cC_\lambda))$ is a $2$-$(q,4,3)$ design with
$q(q-1)/4$ blocks and $q-1$ parallel classes. Consequently
\eqref{eq:code-resolution} is a $(2,3)(1,1)$-double resolution  of the Boolean $\SQS(2^m)$.
\end{theorem}
\begin{proof}
Fix $\lambda\in\Lambda$ and choose $t\in F\setminus\{0,1\}$ with
$J(t)=\lambda$. For every $s\ne0$, there is a unique $a\in F^*$ with
\begin{equation*}\label{eq:scalar-syndrome}
 a^3t(t+1)=s.
\end{equation*}
By Lemma~\ref{lem:moments}, the incidence vector of
$U=a\{0,1,t,1+t\}$ has syndromes
\begin{equation}\label{eq:scaled-moments}
  S_3(\mathbf1_{U})=s,\qquad  S_5(\mathbf1_{U})=a^5t(t+1)(t^2+t+1),\qquad  S_5(\mathbf1_{U})^3=\lambda s^5.
\end{equation}
It therefore belongs to $\cL_{\lambda,s}$. The $q/4$ distinct
additive cosets of $U$ have the same syndromes, so their incidence
vectors also lie in $\cL_{\lambda,s}$.

Two distinct weight-four codewords in one coset of $\cK$ differ by a
nonzero codeword of $\cK$. Their distance is at least eight by
Lemma~\ref{lem:bch}; hence their supports are disjoint. The $q/4$
translates already cover all coordinates, so they exhaust the
weight-four codewords in $\cL_{\lambda,s}$. This proves that
$\Bfour(\cL_{\lambda,s})$ is a parallel class. The zero coset $\cK$
has no weight-four codewords as its minimum distance is eight. Thus $\Bfour(\cC_\lambda)$ is the disjoint
union of $q-1$ parallel classes, that is the second partition in (\ref{eq:code-resolution}). It has $q(q-1)/4$ blocks altogether.

By Lemma~\ref{lem:affine}, $\AGL(1,q)$ fixes the code
$\cC_\lambda$. It also preserves its
weight-four support set $\Bfour(\cC_\lambda)$. Since the group  $\AGL(1,q)$ is doubly transitive on $F$, all
unordered point pairs occur in the same number of blocks of
$\Bfour(\cC_\lambda)$. Counting pairs inside blocks gives
\[
 \lambda=\frac{\binom42\,q(q-1)/4}{\binom q2}=3.
\]

Finally, every codeword of $\cH$ of weight four has support
$B=b+a\{0,1,t,1+t\}$ for some $a\in F^*$ and $t\ne0,1$. %: translate one point to zero and normalize a nonzero direction vector.
 By~\eqref{eq:scaled-moments} and Lemma \ref{lem:moments}, its cubic syndrome is nonzero and
\begin{equation*}\label{eq:moment-invariant}
 \frac{S_5^3(\mathbf1_B)}{S_3^5(\mathbf1_B)}=J(t)\in\Lambda.
\end{equation*}
It therefore belongs to exactly one $\cC_\lambda$. This proves the
first partition in~\eqref{eq:code-resolution}. % without invoking Theorem~\ref{thm:geometry}.
\end{proof}

\begin{remark}\label{rem:no-partition}
The partition in Theorem~\ref{thm:coding} concerns weight-four
supports. For $m\ge5$, the codes $\cC_\lambda$ share $\cK$ and do
not cover $\cH$: surjectivity of $\sigma$ gives words with $S_3=0$
and $S_5\ne0$, which belong to none of them. Thus these codes are
not a partition of the entire extended Hamming code.
\end{remark}

\section{Correspondence of the two constructions and beyond}\label{sec:equivalence}
The preceding sections give independent proofs of the two double resolutions.
Here the first subsection identifies their resolution class labels and block sets exactly. Beyond the complete description of the double resolution, we display translate partitions of the extended Hamming code in  the second subsection.

\subsection{Correspondence}

\begin{theorem}%[Exact correspondence]
	\label{thm:equivalence}
Let $T$ be the representative set in Construction~\ref{con:geometry}.
The two maps
\begin{equation*}\label{eq:label-bijections}
 T\longrightarrow\Lambda,\quad t\longmapsto J(t);
 \qquad
 F^*\longrightarrow F^*,\quad a\longmapsto a^3t(t+1)
\end{equation*}
are bijective, with $t\in T$ fixed in the second map. For every $t\in T$
and $a\in F^*$,
\begin{equation}\label{eq:exact-parallel}
 \mathcal P_{t,a}
%  =\mathcal P_{J(t),\,a^3t(t+1)}
  =\Bfour\!\left(\cL_{J(t),\,a^3t(t+1)}\right),
\end{equation}
%Consequently,
\begin{equation}\label{eq:exact-design}
 \mathcal D_t=\Bfour(\cC_{J(t)}).
\end{equation}
The two constructions yield the same blocks, the same $(2,3)$-resolution
classes, and the same parallel classes on the fixed point set $F$.
\end{theorem}
\begin{proof}
The first bijection follows from Lemma~\ref{lem:J}, and the second
from the fact that cubing permutes $F^*$. For a block in
$\mathcal P_{t,a}$, Lemma~\ref{lem:moments} gives exactly the
syndrome pair in~\eqref{eq:scaled-moments}. Thus its incidence
vector lies in $\cL_{J(t),a^3t(t+1)}$.

Conversely, take a weight-four word $c\in\cL_{J(t),a^3t(t+1)}$. Its
syndrome pair $(S_3(c),S_5(c))$ agrees with the pair of the direction $aU_t$, since
cubing is injective and $S_5^3=J(t)S_3^5$. The final assertion of
Lemma~\ref{lem:moments} determines its direction uniquely as
$aU_t$. Its support is therefore a translate of $aU_t$, proving
\eqref{eq:exact-parallel}. Taking the union over $a\in F^*$ and
using the second bijection proves~\eqref{eq:exact-design}.
\end{proof}

The correspondence at the two levels of resolutions is summarized as follows:
\begin{center}
\begin{tabular}{lll}
\toprule
Level & Geometric description & Coding description\\
\midrule
$(2,3)$-resolution class & Scalar orbit $[t]$ & $S_5^3=J(t)S_3^5$\\
Parallel class & Direction $aU_t$ & $S_3=a^3t(t+1)$ within $\cC_{J(t)}$\\
\bottomrule
\end{tabular}
\end{center}
%No coordinate permutation is needed to pass between the two
%descriptions. The code formulation identifies the direction
%polynomial with a pair of BCH syndromes and its scalar invariant
%with $B^3/A^5$.

\subsection{Translate partitions of the extended Hamming codes}

%In this subsection, all translations of words use binary vector addition.

%Let $q=2^m$, $F=\F_q$, with the dimension $m\ge 4$. 
In the case of  $q=2^m$ with $m\ge 4$ even, the Boolean $\SQS(q)$ has a $(2,1)(1,1)$-double resolution~\cite{BLW,ZZ}. This is established by decomposing the extended Hamming code into  translates of the extended Preparata code, a nolinear binary code with parameters
$(q,2^{q-2m},6)$.

By Theorem \ref{thm:coding}, there is also a coding  realization of the  $(2,3)(1,1)$-double resolution of the Boolean $\SQS(q)$. %, supported by the minimum codewords of the extended Hamming code $\cH$. 
The codes $\mathcal C_\lambda$ of
Construction~\ref{con:coding} have size $2^{q-2m-1}$ and minimum
distance four. Their pairwise intersections equal $\mathcal K$,
but they do not partition $\mathcal H$. What they partition is the
set of weight-four codewords of $\mathcal H$. Their support designs have
strength two, index three and are resolvable, whose  parallel classes are determined  by a nonzero 
coset of the extended BCH code $\mathcal K$. %Thus the odd-dimensional construction provides a coding-theoretic realization of a $(2,3)(1,1)$-double resolution.
As a comparison with the even dimension case, here we turn to a real translate partition of the extended Hamming code $\cH$, which is 
naturally determined  by an individual $\mathcal C_\lambda$ (with any fixed $\lambda$). However, that partition gives a decomposition into a series of different designs, as the following proposition shows.

\begin{proposition}%[A translate partition for a fixed odd-dimensional code]
	\label{prop:odd-translate-partition}
	Let $q=2^m$, where $m\ge5$ is odd and fix $\lambda\in\Lambda$. For $z\in F$, let
	\[
	\mathcal C_{\lambda,z}
	=\{c\in\mathcal H: S_5(c)+\rho_\lambda  S_3(c)^e=z\}.
	\]	Then the extended Hamming code has a partition
	$
	\mathcal H=\bigsqcup_{z\in F}\mathcal C_{\lambda,z},
	$
	and all parts $\mathcal C_{\lambda,z}$ are translates of $\mathcal C_\lambda$.
	The weight-four supports in $\mathcal C_{\lambda,0}=\mathcal C_\lambda$ form a resolvable
	$2$-$(q,4,3)$ design already constructed. For each $z\ne0$,
	the weight-four supports in $\mathcal C_{\lambda,z}$ have a partition into
	$(q-8)/6$ parallel classes, and hence form a resolvable
	$1$-$(q,4,(q-8)/6)$ design with $q(q-8)/24$ blocks.
	They do not form a $2$-design.
\end{proposition}

\begin{proof}
	Recall that
	$
	\mathcal H
	=\{c\in\mathbb F_2^F:
	\pi(c)=0,\ S_1(c)=0\}.
	$
	By Lemma~\ref{lem:bch}, the binary linear map
	$
	\sigma:\mathcal H\rightarrow F^2,$ $
	\sigma(c)=(S_3(c),S_5(c))
	$
	is surjective and
	$
	\ker\sigma=\mathcal K.
	$ Obviously $\mathcal C_{\lambda,0}=\mathcal C_\lambda$ and its weight-four codewords support a resolvable 	$2$-$(q,4,3)$ design by Theorem \ref{thm:coding}.
	
	We first construct a binary linear section of the restriction
	of $\sigma$ to $\ker S_3$. Let
	$
	W=\ker(S_3)
	=\{c\in\mathcal H:S_3(c)=0\}.
	$
	Consider the linear map
	$
	\beta:W\rightarrow F,$ 
	$	\beta(c)=S_5(c).
	$
	Since $\sigma$ is surjective, for every $z\in F$ there exists
	$c\in\mathcal H$ such that
	$
	\sigma(c)=(0,z).
	$
	In particular, $c\in W$ and $\beta(c)=z$. Thus $\beta$ is
	surjective.
	
	Choose an $\mathbb F_2$-basis
	$\{\eta_1,\ldots,\eta_m\}$ of $F$. For each $i$, choose
	$u^{(i)}\in W$ such that
	$
	S_5(u^{(i)})=\eta_i.
	$
	For
	$
	z=\sum_{i=1}^m z^{(i)}\eta_i,$ $ z^{(i)}\in\mathbb F_2,
	$
	define
	$
	v{(z)}=\sum_{i=1}^m z^{(i)} u^{(i)}.
	$
	Then $z\mapsto v{(z)}$ is an $\mathbb F_2$-linear map satisfying
	\begin{equation}\label{eq:odd-section} 
		\pi(v{(z)})=0,\qquad
		S_3(v{(z)})=0,\qquad
		S_5(v{(z)})=z,\qquad v{(0)}=0.
	\end{equation}
	
	Recall that %the cubing map on $F$ is bijective (as $3\nmid q-1$),	
	%	$
	%	\rho_\lambda=\lambda^{1/3},
	%	$
	%	$e=\frac{q+4}{3}.
	%	$
	%	It then follows that 
	%	Thus
	$
	\mathcal C_\lambda
	=\{c\in\mathcal H:
	S_5(c)+\rho_\lambda S_3(c)^e=0\}.
	$	
	For convenience, define
	$$
	\Phi_\lambda:\mathcal H\longrightarrow F,\qquad
	\Phi_\lambda(c)=S_5(c)+\rho_\lambda S_3(c)^e.
	$$
	By definition,
	$
	\mathcal C_{\lambda,z}
	=\Phi_\lambda^{-1}(z),
	$
	$\mathcal C_{\lambda,0}=\mathcal C_\lambda.
	$
	Since $S_3$ and $S_5$ are $\mathbb F_2$-linear, equation
	\eqref{eq:odd-section} gives, for every $c\in\mathcal H$,
	%\begin{align*}%\label{eq:odd-A-translate}
	$	S_3(c+v{(z)})=S_3(c),$ 
	$S_5(c+v{(z)})=S_5(c)+z.$ %\label{eq:odd-B-translate}  
	%\end{align*}   
	It then follows that
	\begin{equation}\label{eq:odd-Phi-translate}
		\Phi_\lambda(c+v{(z)})
		=\Phi_\lambda(c)+z.
	\end{equation}
	We now show that
	\begin{equation}\label{eq:odd-fibre-coset}
		\mathcal C_{\lambda,z}=\mathcal C_\lambda+v{(z)}.
	\end{equation}
	Indeed, if $c\in\mathcal C_\lambda$, then
	$\Phi_\lambda(c)=0$, and \eqref{eq:odd-Phi-translate}
	implies
	$
	\Phi_\lambda(c+v{(z)})=z.
	$
	Hence
	$
	\mathcal C_\lambda+v{(z)}
	\subseteq\mathcal C_{\lambda,z}.
	$
	Conversely, if $d\in\mathcal C_{\lambda,z}$, then
	$\Phi_\lambda(d)=z$. By \eqref{eq:odd-Phi-translate},
	$
	\Phi_\lambda(d+v{(z)})=0,
	$
	so $d+v{(z)}\in\mathcal C_\lambda$  and therefore
	$d\in\mathcal C_\lambda+v{(z)}$. This proves
	\eqref{eq:odd-fibre-coset}.
	
	The map $\Phi_\lambda$ is surjective, as the map $\beta$ is. Thus the fibres of $\Phi_\lambda$
	are pairwise disjoint and cover $\mathcal H$. We obtain
	\begin{equation}\label{eq:odd-translate-partition}
		\mathcal H
		=\bigsqcup_{z\in F}\mathcal C_{\lambda,z}
		=\bigsqcup_{z\in F}(\mathcal C_\lambda+v{(z)}).
	\end{equation}
	
	We next study the weight-four supports in $\mathcal C_{\lambda,z}$.
	For $b\in F$, let $T_b$ denote the coordinate permutation
	induced by the translation $x\mapsto x+b$; explicitly,
	$
	(T_b c)_{x+b}=c_x.
	$
	For every $c\in\mathcal H$, clearly
	$
	S_1(c)=\pi(c)=0,
	$ 	$
	S_2(c)=S_1(c)^2=0,$ $
	S_4(c)=S_2(c)^2=0.
	$
	Then expansion in characteristic two
	gives
	\begin{align*}
		S_3(T_b c)
		&=\sum_{x\in F}c_x(x+b)^3
		=S_3(c)+bS_2(c)+b^2S_1(c)+b^3\pi(c)
		=S_3(c),\\
		%	\end{align*}
	%	\begin{align*}
		S_5(T_b c)
		&=\sum_{x\in F}c_x(x+b)^5
		=S_5(c)+bS_4(c)+b^4S_1(c)+b^5\pi(c)
		=S_5(c).
	\end{align*}
	Consequently,	for every $b,z\in F$,
	\begin{equation}\label{eq:odd-coordinate-translation}
		\Phi_\lambda(T_b c)=\Phi_\lambda(c),
		\qquad
		T_b(\mathcal C_{\lambda,z})=\mathcal C_{\lambda,z}.
	\end{equation}

	%	By~\eqref{eq:hamming}, 
	Every weight-four codeword of
	$\mathcal H$ is the incidence vector of an affine 
	plane. Let $P=b+U$ be such a plane, where $U$ is a
	two-dimensional subspace of $F$.
	If $P$ belongs to the weight-four support set of
	$\mathcal C_{\lambda,z}$, then, by
	\eqref{eq:odd-coordinate-translation}, every translate
	$
	P+a=(b+a)+U,\ a\in F,
	$
	also belongs to that support set. As $a$ ranges over $F$,
	these translates run through all distinct additive cosets
	of $U$. Hence the weight-four supports in each
	$\mathcal C_{\lambda,z}$ are a union of complete parallel
	classes.
	
	It remains to determine the number of these parallel
	classes for $z\ne0$. We first show that all nonzero fibres
	contain the same number of weight-four words.
	
	For $\alpha\in F^*$, let $M_\alpha$ be the coordinate
	permutation induced by $x\mapsto\alpha x$, namely
	$
	(M_\alpha c)_{\alpha x}=c_x.
	$
	Then
	$
	S_3(M_\alpha c)=\alpha^3S_3(c),
	$
	$S_5(M_\alpha c)=\alpha^5S_5(c).
	$
	Therefore
	\begin{align*}
		\Phi_\lambda(M_\alpha c)
		&=\alpha^5S_5(c)
		+\rho_\lambda\alpha^{3e}S_3(c)^e\\
		&=\alpha^5
		\bigl(S_5(c)+\rho_\lambda S_3(c)^e\bigr).	\end{align*}
	%because 	$	\alpha^{3e}=\alpha^{q+4}=\alpha^5.	$
	Thus
	\begin{equation}\label{eq:odd-multiplication}
		M_\alpha(\mathcal C_{\lambda,z})
		=\mathcal C_{\lambda,\alpha^5z}.
	\end{equation}
	
	Since $m$ is odd, $\gcd(5,q-1)=1$. Hence the map
	$
	F^*\rightarrow F^*,\ \alpha\mapsto\alpha^5
	$
	is bijective. It follows from~\eqref{eq:odd-multiplication}
	that the coordinate multiplication group acts transitively
	on the nonzero fibres. In particular,
	$
	|\mathcal B_4(\mathcal C_{\lambda,z})|
	=
	|\mathcal B_4(\mathcal C_{\lambda,z'})|
	\ (z,z'\in F^*).
	$
	%where $\mathcal B_4(D)$ denotes the set of supports of the weight-four words in $D$.
	
	%	By~\eqref{eq:hamming},
	Since the weight-four
	codewords in $\mathcal H$ support an $\SQS(q)$, 
	$
	|\mathcal B_4(\mathcal H)|
	%	=\frac{q}{4}\begin{bmatrix}m\\2\end{bmatrix}_2
	=\frac{q(q-1)(q-2)}{24}.
	$
	On the other hand, Theorem~\ref{thm:coding} gives
	$
	\mathcal B_4(\mathcal C_{\lambda,0})
	=\mathcal B_4(\mathcal C_\lambda),
	$
	which is a $2$-$(q,4,3)$ design. Therefore
	$
	|\mathcal B_4(\mathcal C_{\lambda,0})|
	%	=3\frac{\binom q2}{\binom42}
	=\frac{q(q-1)}4.
	$
	Since all $q-1$ nonzero fibres have the same number
	of weight-four words, for each $z\ne0$, using the disjoint partition~\eqref{eq:odd-translate-partition},
	we obtain
	\begin{align}\label{eq:odd-fibre-block-number}
		|\mathcal B_4(\mathcal C_{\lambda,z})|=	\sum_{z\in F^*}
		|\mathcal B_4(\mathcal C_{\lambda,z})|/(q-1)
		&=
		(|\mathcal B_4(\mathcal H)|
		-
		|\mathcal B_4(\mathcal C_{\lambda,0})|)/(q-1)
		%		&=
		%		\frac{q(q-1)(q-2)}{24}
		%		-
		%		\frac{q(q-1)}4\\
		=
		\frac{q(q-8)}{24}.
	\end{align}
	%	Since all $q-1$ nonzero fibres have the same number
	%	of weight-four words, for each $z\ne0$ we have
	%	\begin{equation}\label{eq:odd-fibre-block-number}
		%		|\mathcal B_4(\mathcal C_{\lambda,z})|
		%		=\frac{q(q-8)}{24}.
		%	\end{equation}
	
	Every parallel class of affine planes contains
	$q/4$ blocks. Since distinct directions give disjoint
	parallel classes, and the weight-four supports in
	$\mathcal C_{\lambda,z}$ are a union of complete parallel
	classes, equation~\eqref{eq:odd-fibre-block-number} shows
	that the number of such parallel classes is
	$
	\frac{q(q-8)/24}{q/4}
	=\frac{q-8}{6}.
	$ 
	%	Each parallel class covers every point exactly once.
	%	Consequently, every point occurs in exactly $(q-8)/6$
	%	blocks of $\mathcal B_4(\mathcal C_{\lambda,z})$. 
	Thus
	$
	\bigl(F,\mathcal B_4(\mathcal C_{\lambda,z})\bigr)$
	is a  resolvable
	$1$-$\left(q,4,\frac{q-8}{6}\right)
	$ design.
	
	Finally, suppose that this support set were a
	$2$-$(q,4,\lambda_2)$ design. Counting incidences
	between blocks and unordered pairs of points would give
	$
	\lambda_2
	=
	\frac{|\mathcal B_4(\mathcal C_{\lambda,z})|
		\binom42}{\binom q2}.
	$
	Substituting~\eqref{eq:odd-fibre-block-number}, we obtain
	$
	\lambda_2
	=
	\frac{q(q-8)}{24}
	\frac{6}{q(q-1)/2}
	=
	\frac{q-8}{2(q-1)}, 
	$
	%	For $q\ge32$,
	%	$
	%	0<\frac{q-8}{2(q-1)}<1,
	%	$
	which is not an integer for $q\ge32$. Hence the
	weight-four supports in $\mathcal C_{\lambda,z}$ do not
	form a $2$-design for any $z\ne0$.
\end{proof}

The BCH identification itself is not restricted to odd dimension.
With the checks in (\ref{BCH}), even $m\ge6$ also gives
$\cK$ with parameters $[2^m,2^m-3m-1,8]$; the exceptional case $m=4$ gives a 
$[16,5,8]$ code, since the cyclotomic coset of $5$ has size two.
%For $m\ge6$ even, the patterns for $1,3,5$ still have full period and lie in distinct binary cyclotomic cosets. 
The odd-dimensional
restriction in our double resolution is instead used for the
bijectivity of cubing, the absence of $\F_4$ as a subfield, and the
trivial scalar stabilizers in Lemma~\ref{lem:orbits}.

\section{Doubly resolvable $3$-designs with weight eight from the extended BCH code}\label{sec:beyond}

Section \ref{sec:coding} gives a coding-theoretic construction of the double resolution of the Boolean Steiner quadruple systems. As the kernel of our coding construction, the extended  triple-error-correcting BCH code $\cK$ has  further
incidence properties. Now we carry out further study by constructing doubly resolvable 3-designs in the minimum weight codewords of the extended BCH code $\cK$.

From now on we still use the standing notation $q=2^m$, $F=\F_q$, but the parity of $m$ will be specified if necessary.

\subsection{$3$-Designs from the minimum-weight supports}\label{beyond}
\label{subsec:bch-minimum-design}

The minimum-weight codewords of $\cK$ support $3$-designs, which has already been known,
see Theorem~8, Example~6, and Theorem~10 in \cite{Ding2018}, although this reference uses different presentations.

\begin{proposition}\cite{Ding2018}\label{prop:bch-minimum-design}
	Let $q=2^m$, where $m\ge3$ is odd. Denote 
$
 \mathcal B_8=\{\supp(c):
      c\in\cK,\ \wt(c)=8\}.
$
Then $(F,\mathcal B_8)$ is a simple
$
 3$-$\left(q,8,\frac{q^2-10q+136}{120}\right)
$
design. %, and \begin{equation}\label{eq:bch-A8}
% |\mathcal B_8|=A_8(\cK)
 %  =\frac{q(q-1)(q-2)(q^2-10q+136)}{40320}.
%\end{equation}
%Its strength is exactly $3$.
More generally, for every $w>0$, 
all codewords of  weight $w$ (if non-empty) of $\cK$ support a $3$-design.
\end{proposition}

%
%\begin{remark}\label{rem:bch-small-and-binary}
%When $m=3$, the code $\cK$ with parameters $[8,1,8]$ has a single nonzero word,
%whose support is the whole point set, a trivial design.
%\end{remark}
%

%
%\begin{remark}%This paper concerns the extended BCH code $\cK$ with $m\ge 5$ being odd. Nevertheless, 
%A parallel result with Propostions \ref{prop:bch-minimum-design} %and \ref{prop:bch-affine-subdesign} 
%	may be derived when $m$ is even. By \cite[Theorems
%	4 and 5]{DingZhou}, ${\cal B}_8$ forms a 2-design  for  even $m\ge6$.
%	%$\frac{(q-4)(q^2+6q+68)}{720}.$ 
%		Its index could be computed by using Berlekamp weight distribution and MacWilliams identities.
%	%	Proposition \ref{prop:bch-affine-subdesign} also holds for even $m$ in the items (1), (2) and (4), while the item (3) should be replaced by a 2-design because   $\mathcal A_3$ forms a 3-design but $\mathcal B_8$ gives a  2-design only.
%	% \(
%	%2-\left(q,8,
%	%\frac{(q-4)(q-8)(q-16)}{720}
%	%\right)
%	%\) design. 
%	The proof details are omitted.
%\end{remark}

It is not difficult to show that all the affine \(3\)-flats  of the vector space $F$ over $\F_2$ form a 3-design. Next we
prove that it is a subdesign of the minimum-weight support design of the extended BCH code  $\cK$. Moreover, we characterize these affine flats in $\cK$: they are precisely the weight-eight supports that contain an affine plane. %Consequently, the remaining non-affine supports form another simple \(3\)-design with explicitly determined parameters.

\begin{proposition}\label{prop:bch-affine-subdesign}
	Let $q=2^m$, where $m\ge3$, and let $\mathcal A_3$ be the set of all affine
$3$-flats of the vector space $F$ over $\F_2$.
Then the following hold:
\begin{enumerate}
\item[(1)] $\mathcal A_3\subseteq\mathcal B_8$; 
\item[(2)]
$(F,\mathcal A_3)$ is a simple
$
3$-$\left(q,8,\frac{q-4}{4}\right)
$
design;  
\item[(3)] For odd $m\ge7$, $\mathcal N_8:=\mathcal B_8\setminus\mathcal A_3$ forms the block set of a simple
$
3$-$\left(q,8,\frac{(q-8)(q-32)}{120}\right)
$
design;
\item[(4)] A member of $\mathcal B_8$ contains an affine plane if and
only if it belongs to $\mathcal A_3$.
\end{enumerate}
\end{proposition}

\begin{proof}
(1)	We  show that every affine \(3\)-flat of $F$ is the
	support of a minimum-weight codeword of $\cK$.
	
Take any affine \(3\)-flat of $F$, say
	\(
	B=b+U,
\
	U=\langle u_1,u_2,u_3\rangle_{\F_2},
	\)
	where $u_1,u_2,u_3$ are linearly independent over $\F_2$.
	Thus
	$
	B=
	\left\{
	b+t_1u_1+t_2u_2+t_3u_3:
	(t_1,t_2,t_3)\in\F_2^3
	\right\}.
$	
	We regard $x=b+t_1u_1+t_2u_2+t_3u_3$ as an
	$F$-valued function on $\F_2^3$. Since $F$ has characteristic
	two and $t_i^2=t_i$ for $t_i\in\F_2$, we have
	$	x^j=b^j+\sum_{i=1}^3u_i^jt_i,\  j=2,4.
		$
	Consequently, each of $x,x^2,x^4$ has algebraic degree
	at most one in the variables $t_1,t_2,t_3$.
	Since
	\(
	x^3=x\cdot x^2,\  x^5=x\cdot x^4,
	\)
	the functions $x^3$ and $x^5$ have algebraic degree
	at most two after using $t_i^2=t_i$. 	
	The following is elementary. For any
	$I\subseteq\{1,2,3\}$ with $|I|\le 2$, put
	\(
	M_I(t_1,t_2,t_3)=\prod_{i\in I}t_i.
	\)
	Then careful calculation gives
	\(
	\sum_{ t\in\F_2^3}
	M_I( t)=0,
	\)
	because $F$ has characteristic two. By linearity, the sum
	over $\F_2^3$ of every $F$-valued polynomial of algebraic
	degree at most two is zero.	
	Applying this fact to $x$, $x^3$ and $x^5$, respectively,
	gives
	$
	\sum_{x\in B}x^j=0,\ j=1,3,5.
	$
	Moreover, $|B|=8$ is even. Hence the incidence vector
	$\mathbf1_B$ satisfies
	\[
	\pi(\mathbf1_B)=0,\qquad
	S_1(\mathbf1_B)=S_3(\mathbf1_B)=S_5(\mathbf1_B)=0.
	\]
	Thus $\mathbf1_B\in\cK$. Since $|\supp(\mathbf1_B)|=8$
	and $d(\cK)=8$ by Lemma~\ref{lem:bch}, we conclude that
	$
	\mathcal A_3\subseteq\mathcal B_8.
	$
	
(2)	%We determine the number of blocks of $\mathcal A_3$. It is immediate that
%		\begin{equation}\label{eq:number-affine-3-subspaces}
%		|\mathcal A_3|
%		=
%		\frac q8\begin{bmatrix}m\\3\end{bmatrix}_2
%		=\frac q8\cdot \frac{(2^m-1)(2^m-2)(2^m-4)}
%		{(2^3-1)(2^3-2)(2^3-4)}=
%		\frac{q(q-1)(q-2)(q-4)}{1344},
%	\end{equation}
	We now verify that ${\cal A}_3$ forms a $3$-design. Let
	$x,y,z\in F$ be three distinct points. Their affine span
	is the unique affine plane
	$
	\{x,y,z,x+y+z\}.
$
	Its direction is
	$
	W=\langle y-x,z-x\rangle_{\F_2}.
	$
	 An affine \(3\)-flat containing
	$x,y,z$ must have the form $x+U$, where
	$
	W\subseteq U\subseteq F,\ 
	\dim_{\F_2}U=3.
	$
%	The subspaces $U/W$ are precisely the one-dimensional
%	subspaces of the quotient space $F/W$, whose dimension
%	over $\F_2$ is $m-2$.
	 Therefore the number of affine
	$3$-flats containing $\{x,y,z\}$ is %the Gaussian binomial coefficient 
	$$
	\begin{bmatrix}m-2\\1\end{bmatrix}_2
	=
	\frac{2^{m-2}-1}{2-1}
	=
	\frac{q-4}{4}.
$$
	This number is independent of the choice of the three
	distinct points. Hence
	$
	(F,\mathcal A_3)$
	 is a 
	$3$-$\left(q,8,\frac{q-4}{4}\right)$
	 design.
	
(3)	By Proposition~\ref{prop:bch-minimum-design},
	$(F,\mathcal B_8)$ is a simple
	$
	3$-$\left(q,8,\frac{q^2-10q+136}{120}\right)
$
	design. Since $\mathcal A_3\subseteq\mathcal B_8$ is a simple $3$-$\left(q,8,\frac{q-4}{4}\right)$ design, deleting the blocks of $\mathcal A_3$ from
	$\mathcal B_8$ leaves a simple $3$-design. Its index is
	\[
	\begin{aligned}
		\lambda'
		&=
		\frac{q^2-10q+136}{120}
		-\frac{q-4}{4}
%		&=
%		\frac{q^2-40q+256}{120}\\
%		&
		=
		\frac{(q-8)(q-32)}{120}.
	\end{aligned}
	\]
%	For odd $m\ge7$, we have $q\ge128$, so $\lambda'>0$.
%	Thus the remaining blocks form the asserted 	simple $3$-design.
	
(4)	
We claim
	that a block $D\in\mathcal B_8$ contains an affine plane
	if and only if $D\in\mathcal A_3$.	
	The reverse implication is immediate, as every affine
	$3$-flat contains affine planes.
	
	For the forward implication, suppose that $D\in\mathcal B_8$
	contains an affine plane $P$. Write
	$
	P=\{b,b+u,b+v,b+u+v\},
	$
	where $u,v$ are linearly independent over $\F_2$.
	Since $\mathbf1_D\in\cK$, we have
	$
	\sum_{x\in D}x=0.
	$
	Also,
	$
	\sum_{x\in P}x=0.
	$
	Consequently, 
	$
	\sum_{x\in Q}x=0,
	$ where $Q=D\setminus P$. 
 Hence $Q$ 	is also an affine plane. 
 %and can be written as 	$
%	Q=\{x_1,x_2,x_3,x_1+x_2+x_3\}.	$
	
	Furthermore, since $\mathbf1_D\in\cK$,
	$
	S_3(\mathbf1_D)=S_5(\mathbf1_D)=0.
$
	Using $D=P\sqcup Q$ and the additivity of the power-sum
	checks, we obtain
$
		S_3(\mathbf1_P)=S_3(\mathbf1_Q),$
	$	S_5(\mathbf1_P)=S_5(\mathbf1_Q).
$	By Lemma~\ref{lem:moments}, the cubic syndrome of an
	affine plane is nonzero, and its pair of cubic and
	quintic syndromes uniquely determines its direction.
	Therefore $P$ and $Q$ have the same direction subspace.	
	Since $P$ and $Q$ are disjoint affine planes, there exist
	$b,c\in F$ with
	\[
	P=b+W,\qquad Q=c+W,\qquad c-b\notin W.
	\]
	It follows that
	$
	D=P\cup Q
	=b+\langle W, c+b\rangle_{\F_2},
	$
	which is an affine \(3\)-flat. Thus $D\in\mathcal A_3$,
	completing the proof.
\end{proof}

% Insert after Proposition~\ref{prop:bch-affine-subdesign}
% and before Section~\ref{sec:examples}.
% This fragment replaces the previous weight-eight resolution subsection.

\subsection{Doubly resolvable $3$-designs with block size eight}
\label{subsec:bch-double-resolutions}
Proposition \ref{prop:bch-affine-subdesign} partitions the minimum-weight support design ${\cal B}_8$ of $\cK$ into  two parts: the affine part ${\cal A}_3$ and the non-affine
parts $\mathcal N_8=\mathcal B_8\setminus\mathcal A_3$.
We now investigate the double resolutions of the two parts.  
%As in
%\eqref{eq:double-definition}, a $(2,\mu)(1,1)$-double resolution
%of a $3$-$(q,8,\lambda)$ design is a partition of its block set into
%$2$-$(q,8,\mu)$ designs, each of which is resolved into parallel classes.

\begin{theorem}%[The affine subdesign]
	\label{thm:affine-double-resolution}
	Let $q=2^m$, where $m\ge3$, and let $\mathcal A_3$ be the set of all
	affine $3$-flats of $F$. Then the following statements hold:
	\begin{enumerate}
		\item[(1)] If $3\nmid m$, then $(F,\mathcal A_3)$ admits a
		$(2,7)(1,1)$-double resolution. To be specific, $\mathcal A_3$ has a partition into $(q-2)(q-4)/168$ resolvable
		$2$-$(q,8,7)$ designs. The index $7$ is optimal with
		respect to the existence of a $2$-$(q,8,\mu)$ design.
		\item[(2)] If $3\mid m$, then $\mathcal A_3$ can be partitioned into one
		resolvable $2$-$(q,8,1)$ design and $(q^2-6q-16)/168$
		resolvable $2$-$(q,8,7)$ designs.
%		\item For any positive integer $\mu$, $(F,\mathcal A_3)$ admits a
%		$(2,\mu)(1,1)$-double resolution if and only if the binary
%		Grassmannian $G_2(m,3)$ can be partitioned into
%		$1$-$(m,3,\mu)_2$ subspace designs. In particular, the case
%		$\mu=1$ is equivalent to the existence of a partition of
%		$G_2(m,3)$ into $3$-spreads.
	\end{enumerate}
\end{theorem}

\begin{proof} By Proposition \ref{prop:bch-affine-subdesign},
		$(F,\mathcal A_3)$ is a $3$-$(q,8,(q-4)/4)$ design.
	Let $\mathcal G_3$ denote the set of all 3-subspaces of $\F_2^m$ over $\F_2$. For $U\in\mathcal G_3$, let
	$\mathcal P_U=\{b+U:b\in F\}$, with distinct additive cosets taken.
	Then $\mathcal P_U$ is a parallel class of $q/8$ blocks. Since every
	affine subspace has a unique direction,
	\begin{equation}\label{eq:affine-direction-partition}
		\mathcal A_3=\bigsqcup_{U\in\mathcal G_3}\mathcal P_U.
	\end{equation}
	
	The group $F^*$ acts on $\mathcal G_3$ by scalar multiplication.
	For $U\in\mathcal G_3$, let $H_U=\{a\in F^*:aU=U\}$ and
	$\mathcal O(U)=\{aU:a\in F^*\}$. Since $au=u$ for $a\in H_U$ and $u\in U\setminus\{0\}$
	implies $a=1$, the action of $H_U$ on $U\setminus\{0\}$
	is free. Hence every orbit has length $|H_U|$, and so
	$|H_U|\mid7$. Moreover, since $H_U\le F^*$, we have
	$|H_U|\mid q-1$.  %Since $H_U$ acts freely on 	$U\setminus\{0\}$, its order divides both $7$ and $q-1$. 
	In particular,
	$|H_U|\in\{1,7\}$. The block set
	\begin{equation}\label{eq:affine-orbit-design}
		\mathcal D_U=\bigsqcup_{V\in\mathcal O(U)}\mathcal P_V
		=\{b+aU:a\in F^*,\ b\in F\}
	\end{equation}
	is an orbit of $\AGL(1,q)$ and hence a $2$-design by double
	transitivity. Since $|\mathcal O(U)|=(q-1)/|H_U|$ and each
	$V\in\mathcal O(U)$ has exactly $q/8$ distinct
	additive cosets in $F$, we have
	$|\mathcal D_U|=q(q-1)/(8|H_U|)$. Hence its index as a $2$-design is
	$|\mathcal D_U|\binom82/\binom q2=7/|H_U|$.
	Equation~\eqref{eq:affine-orbit-design} also gives a resolution into
	$(q-1)/|H_U|$ parallel classes. Taking one representative of each
	scalar orbit gives a partition of $\mathcal A_3$ into these resolvable
	orbit designs.
	
	Suppose first that $3\nmid m$. Since the multiplicative order of $2$
	modulo $7$ is three, $7\nmid q-1$, and hence $|H_U|=1$ for every
	$U\in\mathcal G_3$. All orbit designs therefore have index seven.
	The number of constituents is
	\[
	{2^{m-3}\over q(q-1)/8}\begin{bmatrix}m\\3\end{bmatrix}_2%=\frac{1}{q-1}\begin{bmatrix}m\\3\end{bmatrix}_2
	=\frac{(q-2)(q-4)}{168}.
	\]
	Furthermore, the replication number of any $2$-$(q,8,\mu)$ design
	is $\mu(q-1)/7$. Its integrality forces $7\mid\mu$, so the index
	seven is optimal. This proves~{\rm(1)}.
	
	Suppose next that $3\mid m$. If $|H_U|=7$, then $H_U=\F_8^*$,
	by the uniqueness of the subgroup of order seven in $F^*$. For
	any $u\in U\setminus\{0\}$, we have $u\F_8^*\subseteq U\setminus\{0\}$,
	and thus $U=u\F_8$. Conversely,
	each such subspace has scalar stabilizer $\F_8^*$. There is therefore
	exactly one short orbit, $\{a\F_8:a\in F^*\}$, of length $(q-1)/7$.
	It gives a resolvable $2$-$(q,8,1)$ design. All other orbits have
	length $q-1$ and give resolvable $2$-$(q,8,7)$ designs. Their number is
	\[
	\frac{1}{q-1}\left(\begin{bmatrix}m\\3\end{bmatrix}_2
	-\frac{q-1}{7}\right)
	=\frac{(q-2)(q-4)-24}{168}.
	\]
	This proves~{\rm(2)}.
%	
%	For~{\rm(3)}, suppose that $\mathcal G_3=\bigsqcup_{i\in I}\mathcal S_i$,
%	where each $\mathcal S_i$ is a $1$-$(m,3,\mu)_2$ subspace design,
%	that is, each binary $1$-subspace is contained in exactly $\mu$
%	members of $\mathcal S_i$. Put
%	$\mathcal D_i=\bigsqcup_{U\in\mathcal S_i}\mathcal P_U$.
%	For distinct $x,y\in F$, a block of direction $U$ contains both
%	points if and only if $x+y\in U$, in which case $x+U$ is the unique
%	such block of direction $U$. Thus the pair $\{x,y\}$ occurs in
%	exactly $\mu$ blocks of $\mathcal D_i$. It follows from
%	\eqref{eq:affine-direction-partition} that the $\mathcal D_i$ give
%	the required double resolution.
%	
%	Conversely, suppose that $\mathcal A_3$ is partitioned into
%	$2$-$(q,8,\mu)$ designs with block sets $\mathcal D_i$, and put
%	$\mathcal S_i=\{D\in\mathcal D_i:0\in D\}$. Each such block is a
%	linear $3$-subspace. The $\mathcal S_i$ partition $\mathcal G_3$,
%	and for every $d\in F^*$, the pair $\{0,d\}$ is contained in
%	exactly $\mu$ blocks of $\mathcal D_i$. Thus each $\mathcal S_i$ is
%	a $1$-$(m,3,\mu)_2$ subspace design. For $\mu=1$, these subspace
%	designs are precisely $3$-spreads.
\end{proof}

\begin{remark}
	
	 For any positive integer $\mu$, $(F,\mathcal A_3)$ admits a
	$(2,\mu)(1,1)$-double resolution if and only if ${\cal G}_3$ (i.e., the 
	Grassmannian $G_2(m,3)$) can be partitioned into
	$1$-$(m,3,\mu)_2$ subspace designs. In particular, the case
	$\mu=1$ is equivalent to %the existence of a partition of 	$G_2(m,3)$ into $3$-spreads.	
%	When $3\mid m$ and $m>3$, the orbit partition in
%	Theorem~\ref{thm:affine-double-resolution}{\rm(2)} has unequal pair
%	indices. No nontrivial common-index partition can be obtained solely
%	by merging its complete orbit designs: the constituent containing
%	the unique short-orbit design has index congruent to one modulo seven,
%	whereas every other constituent has index divisible by seven.	
%This reduces the common-index problem to a large set of subspace $1$-designs. 
%	In particular, a resolution with pair index one 	is equivalent to 
	 a $2$-parallelism of $\operatorname{PG}(m-1,2)$. By the scope of this paper, we do not go into more details.
\end{remark}

\begin{theorem}%[The non-affine subdesign]
	\label{thm:bch-nonaffine-double-resolution}
	Let $q=2^m$, where $m\ge7$ is odd. The
	$3$-$(q,8,(q-8)(q-32)/120)$ design $(F,\mathcal N_8)$ admits a
	$(2,56)(1,1)$-double resolution. To be precise, $\mathcal N_8$ has a partition 
	 into $(q-2)(q-8)(q-32)/40320$	resolvable $2$-$(q,8,56)$ designs, each consisting of $8(q-1)$ 	parallel classes.
\end{theorem}

\begin{proof}
	Let $G=\AGL(1,q)$. By~\eqref{eq:affine-moments}, $G$ preserves
	$\cK$ and hence $\mathcal B_8$. Since $G$ also preserves $\mathcal A_3$,
	it preserves $\mathcal N_8$.
	
	Fix $D\in\mathcal N_8$. We first show that its setwise stabilizer
	$G_D$ is trivial. Suppose that $g:x\mapsto ax+b$ belongs to $G_D$.
	If $a=1$ and $b\ne0$, then $D$ is a union of four pairs of the form
	$\{x,x+b\}$. The union of any two such pairs consists of four
	points with sum zero and hence forms an affine plane, contrary to
	Proposition~\ref{prop:bch-affine-subdesign}. 	
	If $a\ne1$, let $h>1$ be the multiplicative order of $a$. The map
	$g$ has a unique fixed point $x_0=b/(1-a)$ and then its permutation on other points can be written as the product of $(q-1)/h$ cycles of length $h$. Now that $g$ fixes $D$, so $D$ is a union of the elements in some such cycles, perhaps plus the fixed point. Note that $|D|=8$ and $h\mid (q-1)$ which is odd, so  $x_0\in D$,	 $h\mid7$ and then $h=7$. In that
	case $3\mid m$, $\langle a\rangle=\F_8^*$, and $D=x_0+u\F_8$ for
	some $u\in F^*$. This again contradicts $D\in\mathcal N_8$.
	Thus $G_D$ is trivial, and the orbit $$\mathcal E_D=\{aD+b:a\in F^*,\ b\in F\}$$
	has size $q(q-1)$. By double transitivity of $G$, it is a $2$-design with
 index $q(q-1)\binom82/\binom q2=56$.
	
	We next show that $\mathcal E_D$ is resolvable. Translating $D$
	within its orbit, we may assume that $0\in D$ and write
	$D=\{0,u_1,\ldots,u_7\}$. Since $\mathbf 1_D\in\cK$, we have
	$\sum_{x\in D}x=0$, and hence $u_7=u_1+\cdots+u_6$.
	The elements $u_1,\ldots,u_6$ are independent over $\F_2$. Otherwise,
	a nonempty subset of these elements would have sum zero, and
	adjoining zero if necessary would give a  subset $E\subseteq D$
	of size $2$, $4$, or $6$ with sum zero. Size two is impossible,
	and size four gives an affine plane in $D$, contrary to
	Proposition~\ref{prop:bch-affine-subdesign}. If $|E|=6$, then
	$D\setminus E$ would be a two-element set with sum zero, again
	impossible.
	
	Extend $u_1,\ldots,u_6$ to $u_1,\ldots,u_m$, a basis of $F$ over $\F_2$. Enumerate the nonzero vectors of $\F_2^3$ as $v_1,\ldots,v_7$.
Define the binary linear map
	$\varphi:F\to\F_2^3$  by $\varphi(u_i)=v_i$ if $1\le i\le6$ and  $\varphi(u_i)=0$ otherwise.
	Since $v_1+\cdots+v_7=0$, this map also satisfies $\varphi(u_7)=v_7$. Thus its restriction to $D$ is
	bijective. With $L=\ker\varphi$, we have $|L|=q/8$ and
	\begin{equation}\label{eq:bch-nonaffine-transversal}
		F=\bigsqcup_{d\in D}(d+L).
	\end{equation}
	Equivalently, every element of $F$ has a unique expression $d+\ell$
	with $d\in D$ and $\ell\in L$. Hence $\{D+\ell:\ell\in L\}$
	is a parallel class.
	
	For $a\in F^*$ and $d\in D$, let
	$\mathcal P_{a,d}=\{a(D+d+\ell):\ell\in L\}$. Each is a parallel
	class, being an affine image of the preceding class. By
	\eqref{eq:bch-nonaffine-transversal}, for fixed $a$ the translations
	$a(d+\ell)$ run through $F$ exactly once. Since $G_D$ is trivial,
	distinct affine maps give distinct blocks in its orbit. Consequently,
	\[
	\mathcal E_D=\bigsqcup_{a\in F^*}\bigsqcup_{d\in D}\mathcal P_{a,d},
	\]
	a resolution into $8(q-1)$ parallel classes. Therefore, $(F,\mathcal E_D)$ is a resolvable 2-$(q,8,56)$ design.

Taking one representative of each $G$-orbit partitions $\mathcal N_8$
into the required resolvable $2$-designs. By
Proposition~\ref{prop:bch-affine-subdesign}, their number is
\[
\frac{|\mathcal N_8|}{q(q-1)}
=\frac{(q-8)(q-32)}{120q(q-1)}\frac{\binom q3}{\binom83}
=\frac{(q-2)(q-8)(q-32)}{40320}.
\]\end{proof}

\begin{corollary}%[The minimum-weight support design]
	\label{cor:bch-full-double-resolution}\label{thm:bch-full-double-resolution}
	Let $q=2^m$, where $m\ge5$ is odd and $3\nmid m$, and let
	$\lambda=(q^2-10q+136)/120$. The design $(F,\mathcal B_8)$ admits a
	$(2,\mu)(1,1)$-double resolution, where
	\[
	\mu=\begin{cases}
		\lambda,&m\equiv5\pmod6,\\
		7\lambda,&m\equiv1\pmod6.
	\end{cases}
	\]
%	The number of constituent designs is $(q-2)/6$ and $(q-2)/42$,	respectively.
\end{corollary}

\begin{proof}	
	By Theorems~\ref{thm:affine-double-resolution} and
	\ref{thm:bch-nonaffine-double-resolution}, the disjoint block sets
	$\mathcal A_3$ and $\mathcal N_8$ are partitioned into
	$n_A=(q-2)(q-4)/168$ resolvable $2$-$(q,8,7)$ designs and
	$n_N=(q-2)(q-8)(q-32)/40320$ resolvable $2$-$(q,8,56)$ designs,
	respectively, for $m\ge7$. When $m=5$, the indices of the two
	$3$-designs $(F,\mathcal A_3)$ and $(F,\mathcal B_8)$ coincide
	by Propositions~\ref{prop:bch-affine-subdesign} and
	\ref{prop:bch-minimum-design}. Since $\mathcal A_3\subseteq\mathcal B_8$,
	we have $\mathcal N_8=\varnothing$, so the same formula gives $n_N=0$.
	
	Let $s=1$ if $m\equiv5\pmod6$ and $s=7$ if $m\equiv1\pmod6$,
	and set $r=(q-2)/(6s)$. Since $q\equiv2\pmod6$, and
	$q\equiv2\pmod7$ when $s=7$, the integer $r$ is positive. We have
	\[
	\frac{n_A}{r}=\frac{s(q-4)}{28},\qquad
	\frac{n_N}{r}=\frac{s(q-8)(q-32)}{6720}.
	\]
	Both quotients are nonnegative integers. 
	Indeed, $4\mid q-4$ and
	$2^6\mid(q-8)(q-32)$. Since $m$ is odd, $q\equiv2\pmod3$ and
	$q\equiv2$ or $3\pmod5$, so $15\mid(q-8)(q-32)$. If $s=1$, then
	$q\equiv4\pmod7$, giving $7\mid q-4$ and $7\mid q-32$.
	If $s=7$, the factor seven is supplied by $s$. These observations
	establish the required divisibilities since $6720=2^6\cdot3\cdot5\cdot7$.
	
	Partition the constituent 2-designs of $\mathcal A_3$ and $\mathcal N_8$  into $r$ groups of equal
	size (allowing empty groups of the second type when $m=5$) respectively. Then
	combine one group from each type. The resulting block sets partition
	$\mathcal B_8=\mathcal A_3\sqcup\mathcal N_8$. Each is a resolvable
	$2$-design, with index
	\[
	7\frac{n_A}{r}+56\frac{n_N}{r}
	=s\left(\frac{q-4}{4}+\frac{(q-8)(q-32)}{120}\right)
	=s\lambda.
	\]
	The resolutions of the disjoint constituent designs combine to
	give the asserted double resolution.
\end{proof}

\section{Concluding remarks}\label{sec:conclusion}

For  $q=2^m$ with odd $m\ge3$, the present paper provides  a coding-theoretic proof for  the existence of  $(2,3)(1,1)$-doubly resolvable $\SQS(q)$s. Together with~\cite{Lu,XBJ}, a coding construction, a geometric construction, and a combinatorial construction are displayed for this  problem. Our construction coincides with the geometric one, but we see more nice designs by considering the codes themselves (for example, Proposition \ref{prop:odd-translate-partition} and doubly resolvable designs in Subsection \ref{subsec:bch-double-resolutions}). The coding construction and the geometric construction resolve the Boolean Steiner quadruple systems, while the combinatorial construction does not necessarily apply. 

Lots of codes give rise to lots of combinatorial designs. Many of these designs were not constructed by combinatorial techniques previously; many have good parameters (high strength, small index, and large automorphism group); and some of them have intrinsic resolvable properties. Our constructions from the extended BCH code also  provide new infinite families of $(2,\mu)(1,1)$-doubly resolvable $3$-designs with block size eight, but the resolutions may not be the optimal (with the smallest possible index $\mu$), for example, Theorem \ref{thm:bch-nonaffine-double-resolution} and Corollary \ref{cor:bch-full-double-resolution}. 
These results leave open the construction of codes supporting $3$-designs with an optimal double resolution.

\bigskip
\noindent{\bf Declaration of generative AI use.} The author used ChatGPT (OpenAI) to assist with language polishing and exploration of some proof ideas. The author  takes responsibility for the accuracy and integrity of the final manuscript.

\end{document}